\documentclass{ar-1col-S2O}
\usepackage{lmodern}
\usepackage{amsmath, amssymb}
\usepackage[numbers]{natbib}
\usepackage{url}
\usepackage{verbatim}
\usepackage{color}
\usepackage[normalem]{ulem}  % \sout{old text} for strikeout
\usepackage{ulem}

\usepackage{hyperref}
\usepackage[normalem]{ulem}
\usepackage{cancel}
\usepackage{mathtools}

\def\fm3{\;\text{fm}^{-3}}

\newcommand \hmu {\hat{\mu}}
\newcommand{\dd}{\mathrm{d}}
\newcommand{\Tpc}{T_{\rm pc}}   % pseudo-critical temp

\renewcommand\sout{\bgroup\color{blue} \ULdepth=-.5ex \ULset}
\jname{Annu. Rev. Nucl. Part. Sci.}
\jvol{77}
\jyear{2027}
\doi{10.1146/((please add article doi))}

\begin{document}

% Page header
\markboth{Karsch et al.}{The QCD Phase Diagram}

% Title
\title{The QCD Phase Diagram:
chiral crossover and deconfinement}

%Authors, affiliations address.
\author{F. Karsch,$^1$ M. Marczenko,$^{2,3}$ K. Redlich,$^{3,4}$ and C.~Schmidt$^1$
\affil{$^1$Fakult\"at f\"ur Physik, Universit\"at Bielefeld, 33615 Bielefeld, Germany}
\affil{$^2$International Institute for Sustainability with Knotted Chiral Meta Matter (WPI-SKCM$^2$), Hiroshima University,  739-8531 Hiroshima, Japan}
\affil{$^3$Institute of Theoretical Physics, University of Wroc\l{}aw, 50-204 Wroc\l{}aw, Poland}
\affil{$^4$ Polish Academy of Sciences (PAN), 50-449  Wroc\l{}aw, Poland}
}

%Abstract
\begin{abstract}
The phase diagram of quantum chromodynamics (QCD) encodes how strong-interaction matter behaves across extremes of temperature and baryon chemical potential. Properties of this matter, consisting of hadrons at low temperature/density and quarks and gluons at high temperature/densities, are deduced
from lattice QCD calculations, functional renormalization group, and various phenomenological approaches, { and} they are studied 
experimentally in heavy-ion collisions. This ongoing vivid research program probes the QCD phase diagram and provides 
insight into properties of the different phases of strong-interaction matter. In this review, we discuss our current understanding
of the influence of chiral symmetry breaking and confinement on the pseudo-critical (crossover) transition at vanishing and small
net-baryon number densities, and discuss chiral symmetry restoration in the vicinity of the liquid-gas phase transition at low temperature. 
We discuss evidence for chiral symmetry restoration and deconfinement in the high temperature/density phase of QCD. 
\end{abstract}

%Keywords, etc.
\maketitle

%Table of Contents
\tableofcontents

% Heading 1
\section{Introduction}

Quantum chromodynamics (QCD) \cite{Gross:2022hyw} is the gauge theory of the strong interaction. 
At high energies, QCD is asymptotically free, indicating that interactions
between its basic constituents, quarks and gluons, become weak.
At low energies, it confines quarks and gluons into color-neutral hadrons.
These basic features are reflected in the thermodynamics of QCD, which
shows that bulk thermodynamics is well described by a hadron resonance gas 
at low temperatures and an asymptotically free quark-gluon gas at high
temperatures. Early on, the drastic difference between confined hadrons on the one side
and almost free quarks and gluons on the other side led to the
postulation of the existence of a phase transition that separates these
two regimes, a confinement-deconfinement phase transition \cite{Cabibbo:1975ig}. 
Its theoretical and experimental study is a major
field of research in particle and nuclear physics that has been pursued 
for more than 50 years \cite{nayak2026quarkgluon}.
\begin{marginnote}[]
\entry{QCD}{A non-Abelian gauge theory, de- scribing 
the inter- action of ($N_c^2-1)$ bosons - the gluons -
and $n_f$ fermions - the quarks, which also exist in $N_c$
different colors.}
\end{marginnote}

Exact symmetries of the Hamiltonian or Lagrangian, 
describing the thermodynamics of statistical systems, 
play a crucial role for the characterization of the phase
structure and for understanding universal critical behavior in the vicinity of
phase boundaries. Their spontaneous breaking at certain values of external
control parameters marks the onset of new phases.
In QCD exact symmetries of the Lagrangian, which exist in the
limit of vanishing as well as infinite values of the quark masses, provide the
cornerstones for an analysis of the phase structure of strong-interaction matter.
Having at hand an order parameter for spontaneous symmetry breaking, which is 
related to the spontaneous breaking of a center symmetry in pure $SU(N_c)$ gauge 
theories \cite{Svetitsky:1982gs}, allowed to rigorously 
understand deconfinement in the infinite quark mass limit.
Similarly, the spontaneous breaking of the $SU(n_f)_L\times SU(n_f)_R$ chiral
symmetry of the QCD Lagrangian, which occurs in
the limit of vanishing quark masses and leads to the generation of
a non-vanishing chiral condensate, gives rise to the so-called chiral
phase transition \cite{Pisarski:1983ms}. 

Global symmetries at low or vanishing temperature also give rise
to the postulation of color-superconducting phases at high densities \cite{Alford:1998mk}
 and to the existence of a first-order transition from the QCD vacuum to nuclear matter,
which defines the starting point for the so-called liquid-gas phase transition in QCD 
\cite{Fukushima:2013rx,Kaiser:2026msy}. Moreover,
various explicitly broken symmetries, which may become ''effectively''
restored at high temperature and/or densities, influence the thermodynamics of QCD. Most
prominently, this includes
the axial $U(1)$ symmetry, which is explicitly broken due to quantum fluctuations giving 
rise to the axial anomaly,
and the chiral spin symmetry \cite{Glozman:2024dzz}
which is also explicitly broken in the QCD Lagrangian \cite{Philipsen:2025lda}.

The discussion of phases of QCD and the interplay between chiral symmetry
restoration on the one hand and deconfinement on the other hand is the main 
objective of this overview.
The theoretical tools used throughout include lattice QCD
alongside Dyson–Schwinger equations and the functional renormalization group (FRG), which allow to explore properties of strongly interacting
matter in the high-density regime where lattice QCD calculations are not feasible. 
Making use of model-independent universality arguments allows one to identify and characterize critical phenomena near phase boundaries. 
On the phenomenological side, hadron resonance gas (HRG) models, which arise from the S-matrix formalism for interacting 
systems and provide tractable descriptions of confined-phase thermodynamics, will be discussed. They allow exploring 
the physics close to the phase boundary, which is probed experimentally in heavy ion collision (HIC) through the analysis
of particle yields and conserved charge fluctuations.

In the following our main focus will be on the discussion of the QCD phase diagram arising
from the breaking of the chiral symmetry and the characterization of properties of the low
and high temperature/density regions in the QCD phase diagram. 

\section{Thermodynamics of strong-interaction matter}
The thermodynamic properties of strong-interaction matter at temperature $T$ and chemical potentials 
$\vec{\mu}=(\mu_B,\mu_Q,\mu_S,\mu_C)$, which couple 
to the conserved charges: baryon number ($B$), electric charge ($Q$) and the quark flavors strangeness ($S$) and charm ($C$),
are encoded in the grand canonical partition function $\mathcal{Z}(T,V,\vec{\mu})$. This partition function is
given in terms of 
a path integral in a Euclidean space-time where the imaginary time (temporal) extent $1/T$ fixes the temperature
of the system,
\begin{equation}
   \mathcal{Z}(T,V,\vec{\mu}) = \int \mathcal{D}A_\mu\, \prod_{f=1}^{n_f}\mathcal{D}{\bar\psi}_f\,\mathcal{D}\psi_f\; e^{-\int_0^{1/T}{\rm d}x_0\int_V {\rm d}^3x{\cal L}_E (A_\mu,\psi_f,{\bar\psi}_f;\,T,\vec{\mu})}\;,
   \label{eq:path}
\end{equation}
where ${\cal L}_E$ is the Euclidean Lagrangian of QCD expressed in terms of fields, $A_\mu$ 
for the bosonic gluon degrees of freedom
and spinor fields $\psi_f$, ${\bar\psi}_f$ for the fermionic 
quark degrees of freedom with flavor $f$.

All bulk thermodynamic observables follow as standard derivatives of the grand potential,  $\Omega = -(T/V) \ln \mathcal{Z}$. In particular, pressure, energy
density and net-number densities are obtained\footnote{We will often use dimensionless variables and observables obtained by rescaling the dimensionful observables with appropriate
powers of the temperature, e.g. $\hat{\mu}_X\equiv \mu_X/T$ or $\hat{p}\equiv p/T^4$.} as
\begin{eqnarray}
\hat{p}\equiv\frac{p}{T^4} &=& \frac{1}{VT^3}\ln\mathcal{Z}(T,V,\vec{\mu}) \; ,
\label{pressure}
\end{eqnarray}
\begin{eqnarray}
    \hat{\epsilon}\equiv\frac{\epsilon}{T^4} &=&\frac{1}{VT^2} \frac{\partial \ln\mathcal{Z}(T,V,\vec{\mu})}{\partial T} 
    = 3 \hat{p} +T \frac{\partial \hat{p}}{\partial T} \; ,
    \;
    \label{energy}
\end{eqnarray}
\begin{equation}
    \hat{n}_X\equiv\frac{n_X}{T^3} =\frac{1}{VT^3} \frac{\partial \ln\mathcal{Z}(T,V,\vec{\mu})}{\partial \hmu_X} \;,\; X=B,\ Q,\ S\; ,\; C\; .
    \label{energy0}
\end{equation}
With this the entropy density is obtained as
   $\hat{s} = \hat{\epsilon} +\hat{p} -\vec{\hat \mu} \vec{\hat{n}} $,
with $\vec{n}=(n_B,n_Q,n_S,n_C)$ denoting the vector of conserved, net-charge densities.

At vanishing values of the chemical potentials, many properties of hot and dense matter 
can be examined through the analysis of in-medium fluctuations of conserved net-charges and their higher-order 
moments, e.g. skewness and kurtosis. They are obtained as so-called generalized susceptibilities\footnote{For vanishing values of one of the subscripts we will drop this sub- as well as the corresponding superscript of the generalized susceptibilities, as commonly done.}
\begin{equation}
\chi_{ijk\ell}^{BQSC}\equiv \chi_{ijk\ell}^{BQSC}(T) =\left. 
\frac{\partial^{i+j+k+\ell} p/T^4}{\partial\hmu_B^i \partial\hmu_Q^j \partial\hmu_S^k\partial\hmu_C^\ell}\right|_{\vec{\mu}=0} \; ,
\label{suscept}
\end{equation}
which are also the expansion coefficients of the pressure at non-zero $\vec{\mu}$,
\begin{eqnarray}
\hat{p} &=& \frac{1}{VT^3}\ln\mathcal{Z}(T,V,\vec{\mu}) 
= \sum_{i,j,k,\ell=0}^\infty
\frac{\chi_{ijk\ell}^{BQSC}}{i!j!k!\ell!} \hmu_B^i \hmu_Q^j \hmu_S^k \hmu_C^\ell\; ,
\label{Pdefinition}
\end{eqnarray}
with $\chi_{0000}^{BQSC}(T,V)\equiv \hat{p}(T,\vec{0},V)$ denoting the pressure at $\vec{\mu}=\vec{0}$.

\section{Phases of QCD and order parameters}
\subsection{The chiral phase transition}
The spontaneous breaking of symmetries is generally analyzed through the calculation of an order parameter and its derivatives with respect to external parameters. In QCD these are the light quark masses, $m_f$, with $f=u, d$,  which couple to the chiral condensates and introduce an explicit symmetry breaking in the QCD Lagrangian,
\begin{eqnarray}
\langle \bar{\psi}\psi\rangle_f &=&
   \frac{T}{V} \frac{\partial}{\partial m_f} \ln \mathcal{Z}
     \; \; ,\;\;
\chi_m^{f} =\frac{\partial \langle \bar{\psi}\psi\rangle_f}{\partial m_f}
 \; .
\label{chiral-order-sus}
\end{eqnarray}
Here $\chi^f_m$ denotes the susceptibility of the chiral order parameter with flavor $f$. For $n_f$ degenerate quark masses, the averaged quark
condensate $\langle \bar{\psi}\psi\rangle_\ell=\sum_f \langle \bar{\psi}\psi\rangle_f/n_f$ defines an order parameter for the spontaneous breaking 
of the $SU(n_f)_L\times SU(n_f)_R$ flavor symmetry of QCD Lagrangian with $n_f$ massless quark degrees of freedom,
\begin{equation}
\lim_{m_\ell\rightarrow 0} 
\langle \bar\psi \psi\rangle_\ell
\begin{cases}
> 0 &,\;\; T< T_c \\
= 0 &\;, \;\; T \ge T_c
\end{cases}
 \; .
 \label{order}
\end{equation}
In the physically realized case of two light quark masses, the chiral phase transition is second order, belonging to the
3d, $O(4)$ universality class.
At $T_c$, the chiral susceptibility $\chi_m^\ell$ diverges.
At non-vanishing values of the two light quark masses, the transition from the low- to high-temperature regime of QCD is a continuous transition.
The chiral susceptibility does not diverge, but has a maximum at a temperature $T_{pc}(m_\ell)$. This defines one of several possible, so-called pseudo-critical temperatures \cite{Ding:2024sux}, which all have the property that they converge to the unique critical temperature $T_c$ when the light
quark masses approach zero.

The chiral phase transition may be analyzed as a function of various external control parameters that do not break the chiral symmetry
of the massless QCD Lagrangian, e.g. the chemical potentials $\vec{\mu}$, which couple to the conserved net charges $\vec{n}$,
as well as the number of flavors $n_f$ 
\cite{Appelquist:2007hu,Miura:2011mc,Cuteri:2021ikv} or the number of  colors $N_c$ \cite{McLerran:2007qj,Hidaka:2008yy,McLerran:2008ua}. 
The phase diagram of QCD, corresponding to $N_c=3$ and two light, almost massless quark flavors, is conventionally drawn in the $(T, \mu_B)$ plane. At $\mu_B \simeq  0$, relevant to conditions in the early universe and to ultra-relativistic heavy-ion collisions at RHIC and the LHC, lattice QCD
calculations have established that the transition from hadronic matter to the quark-gluon plasma (QGP) is a smooth analytic crossover with a pseudo-critical temperature $T_{pc}$ in the range $(155-158)$~MeV \cite{HotQCD:2018pds,Borsanyi:2020fev}, obtained from
several definitions of a pseudo-critical temperature. 
At non-zero $\mu_B$, accessible in HIC at lower collision energies and relevant to neutron-star cores, the pseudo-critical crossover at $T_{pc}(\hmu_B)$ \cite{Bonati:2015bha,HotQCD:2018pds,Borsanyi:2020fev} is expected to sharpen with increasing $\mu_B$ and turn into a line of first-order phase transitions that starts in a second-order critical endpoint (CEP) belonging to the universality class of the three-dimensional Ising model. 
Locating the CEP --- or establishing its absence --- is a central goal of the RHIC Beam Energy Scan (BES-II) program. 
\begin{marginnote}[]
\entry{Pseudo-critical temperature}{A pseudo-critical tem- perature defines a feature of a thermo- dynamic observable, e.g. a maximum, which in the thermo- dynamic limit and in the absence of explicit symmetry breaking will result in singular behavior.}
\end{marginnote}

\begin{figure}
    \includegraphics[width=\typewidth]{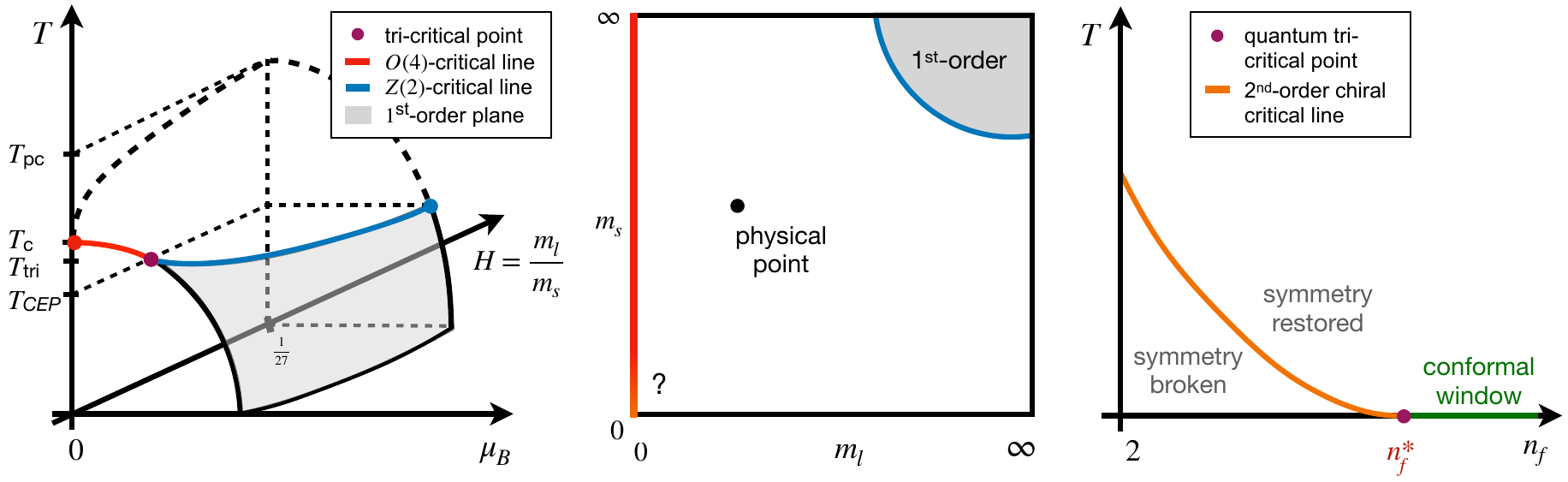}
    \caption{Sketch of the (2+1)-flavor QCD phase diagram in the $(T,\mu_B,H)$-space \textit{(left)} and the order of the QCD transition in the $(m_\ell,m_s)$ quark mass plane of two light and one strange quark mass (Columbia Plot) \textit{(middle)}. The phase diagram in the $(T,n_f)$-plane \textit{(right)}.}
    \label{fig:pdiag}
\end{figure}

When the light quark mass $m_l$, the parameter that controls the explicit breaking of the chiral symmetry, is reduced, the crossover eventually turns into a genuine second-order phase transition in the chiral limit ($m_l\to 0$). The second-order transition persists also for some finite range of $\mu_B>0$, until a tri-critical point is hit at $(T_{tri},\mu_B^{tri})$. 
For larger values of $\mu_B$ the transition turns into first order phase transition. The existence of a tri-critical point at some finite value of $\mu_B$, however, is not yet established in QCD. In fact, its existence is expected to be closely related to the possible existence of the CEP at physical values of the quark masses. The CEP is expected to lie on a line of second order phase transitions that emerges from the tri-critical point for $m_\ell>0$. Our current understanding of the QCD phase diagram is sketched in \textbf{Figure~\ref{fig:pdiag}} ({\it left}). 
\begin{marginnote}[]
\entry{tri-critical point}{A point where a second order phase transi- tion curve meets a first order phase transition curve.}
\end{marginnote}

Recent attempts to quantify the phase diagram will be discussed in subsequent sections in more detail. 

\subsection{The confinement-deconfinement phase transition}

In the limit of infinite quark masses, QCD reduces to a pure $SU(N_c)$ gauge theory with $N_c=3$ denoting the physically relevant case. In pure $SU(N_c)$ gauge theory (no quarks), deconfinement is associated with the spontaneous breaking of the global $Z(N_c)$ center symmetry. An order parameter for 
breaking of this symmetry is the
expectation value of the Polyakov loop (or Wilson line)
\cite{tHooft:1979rtg,McLerran:1981pb},
\begin{marginnote}[]
\entry{center symmetry}{Refers to the Abelian $Z(N)$ center of the non-Abelian $SU(N)$ group. }
\end{marginnote}
\begin{equation}
    L(\vec{x}) =\frac{1}{N_c} {\rm Tr} \ {\rm exp}\left(i\int_0^{1/T}\hspace{-0.2cm} {\rm d}x_0\ A_0 (\vec{x},x_0)\right)\; .
\end{equation}
The expectation value of the Polyakov loop, $L(\vec{x})$ is closely related to the asymptotic behavior of the free energy of a static quark-antiquark pair 
separated by a distance $\vec{r}$, 
\begin{eqnarray}
G_L(\vec{r}) &=& {\rm e}^{-F_{q\bar{q}}(\vec{r},T)/T} =
\langle L(\vec{0}) L^\dagger(\vec{r}) \rangle  \;\; .
\end{eqnarray}
In the limit $|\vec{r}| \to \infty$ the correlation function $G_L(\vec{r})$ may vanish or stay non-zero, {\it i.e.} the free energy,
$F_{q\bar{q}}(\vec{r},T)$, of a heavy (static) quark-antiquark pair may diverge or stay finite. This defines the confinement-deconfinement phase transition in pure $SU(N_c)$ gauge theories,
\begin{eqnarray}
\left| \langle L\rangle\right|^2 &\equiv&
\lim_{|\vec{r}|\rightarrow\infty}
G_L(\vec{r}) 
\begin{cases}
= 0  \Leftrightarrow F_{q\bar{q}} = \infty\; , &\hspace{-0.3cm} T\le T_{d}~~({\rm confined}) \;\; ,\\
> 0 \Leftrightarrow F_{q\bar{q}} < \infty\; , &\hspace{-0.3cm} T> T_{d}~~({\rm deconfined}) \;\; .
\end{cases}
\end{eqnarray}

In the pure gauge limit, the phase transition is first order for $N_c>2$. In QCD with dynamical quarks, the center symmetry is explicitly broken and $\langle L\rangle $ ceases to be an exact order parameter. The first-order phase transition, however, persists down to a critical value of the quark masses, at which the 
transition is second order, and turns into a smooth continuous transition for smaller values of the quark masses. 
Current estimates for heavy quark QCD suggest that the critical pseudo-scalar 
meson mass, at which the deconfinement transition becomes
second order, belonging to the 3d, $Z(2)$ universality class, is about $4$~GeV 
\cite{Cuteri:2020yke,Kanaya:2024hgv}.
The resulting QCD phase diagram in the plane of degenerate
up and down quarks and a strange quark is shown in \textbf{Figure~\ref{fig:pdiag}} ({\it middle}).

We finally note that properties of the QCD phase transition are also studied as a function of the number of degenerate light quark flavors, $n_f$
\cite{Appelquist:2007hu,Miura:2011mc}, aiming at an understanding of chiral properties in the vicinity of the
conformal limit $n_f^*$, where asymptotic freedom is lost. 
It has been speculated that a critical point may also exist for larger values of $n_f$ and that the chiral phase transition
may become first order at larger values of $n_f$. However, current understanding is 
that the chiral phase transition remains second order when increasing
$n_f$ and, in fact, remains a continuous second order phase transition up to the conformal limit at $9\le n_f^*\le 12$ \cite{Cuteri:2021ikv}.
The corresponding phase diagram in the $T$-$n_f$ plane is shown in  \textbf{Figure~\ref{fig:pdiag}} ({\it right}).

\section{Hadron resonance gas and the low temperature phase of QCD}
\subsection{Universal mass spectrum and interacting hadronic matter}
 The thermodynamics of the confined phase of QCD is described in terms of an interacting hadron gas. A theoretical framework to implement interactions in a hadron gas in equilibrium, via systematic virial expansion,  is the S-matrix formalism  \cite{Dashen:1969ep,Venugopalan:1992hy,Lo:2017lym}.  There, in a dilute system, the thermodynamic pressure of a hadron gas at finite temperature and density, formulated in the grand canonical (GC) ensemble and undergoing two-body scatterings, $h_1+h_2\to h_1+h_2$, is expressed as
\begin{equation}
    P(T,\vec \mu)=\sum_{i=1,2}P_{i}^{\rm id}(T,\vec\mu) +P^{\rm int}(T,\vec\mu) \; ,
\end{equation}
where $P_{i}^{\rm id}$ corresponds to an ideal-gas contribution of hadrons $h_i$ at temperature $T$ and with chemical potentials $\vec\mu$.
The contribution $P^{\rm int}$, arising from pairwise hadron interactions to the pressure in a given  spin ($j$) and isospin $(I)$  channel, involves an integral over the invariant mass $M$~\cite{Lo:2017lym},
\begin{equation}\label{eqn:pressure}
     P^{\rm int}(T,\vec\mu) 
   \approx %\sum_{I,j} 
   \int_{m_{\rm th}}^\infty dM~ \frac{ 1}{\pi}  \frac{d \delta^I_j}{dM}  P^{\rm id}(T,\vec\mu,M)  \; ,
\end{equation}
where $\delta^I_j$ is the scattering phase shift in the $(I,j)$-channel, and  $P^{id}(T,\vec\mu,M)$ is the ideal gas pressure of particles with mass $M$.
In the presence  of attractive interactions, driven by the formation of a resonance of mass $m$ with vanishing width ($\Gamma\to 0$), 
the spectral density becomes, $d\delta^I_j/dM\equiv d\delta_ {\rm res}/dM\to 2\pi M\delta(M^2-m^2)$, and the interaction contribution thus reduces to 
$P^{\rm int}=P^{\rm id}(T,\vec\mu,m)$. For a finite width,  
$\Gamma >0 $, the spectral density in Eq. \ref{eqn:pressure} is expressed by the Breit-Wigner function, $d\delta_{\rm res}/dM=F^{BW}(M,m)$.

Thus, at leading order in the density expansion and assuming that attractive interactions are dominated by resonance formation, the thermodynamic pressure of the confined phase of QCD can be approximated by a mixture of  ideal gases  of all stable hadrons and resonances, which constitutes the so-called hadron resonance gas (HRG) model 
\cite{Hagedorn:1965st,Andronic:2017pug}.
We note that  non-resonant interactions, including repulsion, can also be accounted for through the scattering phase shift in Eq.~\ref{eqn:pressure} ~\cite{Lo:2017lym}.

To explore properties of the confined phase of QCD, we model the thermodynamic system as a HRG with attractive interactions driven by point-like resonances, {\it i.e.}  of vanishing width. Denoting by $\rho(m)$ the density of states in hadronic matter, the pressure of such a simplified  HRG model reads  
\begin{equation}\label{mpress}
    P(T,\vec\mu) = \int dm\; \rho(m)P^{id}(T,\vec\mu,m) \textrm, ~~{\rm where }~~  \rho(m) = \sum_i d_i \delta \left(m - m_i \right) \textrm,
\end{equation}
and the sum counts all stable hadrons and resonances of mass $m_i$ and spin-degeneracy $d_i$.

Taking into account in  Eq. \ref{mpress} a discrete hadronic spectrum  of all 
experimentally established states listed by the Particle Data Group (PDG) \cite{ParticleDataGroup:2024cfk} 
 defines the so-called PDG-HRG model. Furthermore, the PDG mass spectrum can be extended by not-yet-measured but predicted resonances in the quark model (QM) of hadrons 
 \cite{Capstick:1986ter,Ebert:2011kk}. 
 In this case, the thermodynamic model of the confined phase is referred to as the QM-HRG. In particular, in the following we will compare to QMHRG2020 \cite{Bazavov:2014pvz}, which uses the QM results for hadrons
composed of only light and strange quarks
\cite{Capstick:1986ter,Ebert:2009ub}, as well as with its recent extension 
QMHRG2024c\footnote{While QMHRG2020 uses the PDG list from 2018 \cite{ParticleDataGroup:2018ovx}, QMHRG2024c is based on the 2024 PDG list \cite{ParticleDataGroup:2024cfk} 
and also includes charmed hadrons calculated in QM models.} \cite{Kaczmarek:2025dqt}.

The formulation of the pressure in terms of a density of states, as given in Eq.~\ref{mpress}, can also be used
to formulate the thermodynamics of the confined phase of the pure  $SU(3)$ gauge theory \cite{Marczenko:2025nhj}. In that case, the basic constituents are low-lying glueballs and their resonances. The mass spectrum of glueballs has been calculated in lattice QCD \cite{Meyer:2004gx,Athenodorou:2020ani}. 

\subsection{String mass spectrum of the confined phase}
Inspecting the hadron mass spectrum, it became evident that, with increasing resonance mass, the number  of states becomes so dense that 
the spectrum can be better described by a continuous rather than discrete function. 
Such a description was first  introduced  by Rolf Hagedorn ~\cite{Hagedorn:1965st}, who has shown  that the mass distribution of the produced particles in strongly interacting matter follows a self-similar
composition pattern, predicting an unbounded number of states of increasing mass. He then
concluded that such a growth leads to an exponential hadron mass spectrum, $\rho_H(m)=m^a\exp(m/T_H)$,  with a limiting temperature $T_H$ for strongly interacting hadronic matter~\cite{Hagedorn:1971mc}. 

The exponential growth of the hadronic density of states has been linked to the exponential spectrum in
dual resonance gas models and can be understood within the string description of confinement \cite{Veneziano1995}, 
where a color flux tube is represented by a relativistic string with tension $\sigma$.
In this picture, glueballs correspond to closed strings with no endpoints~\cite{Green_Schwarz_Witten_2012}. Mesons correspond to open strings with a quark and an antiquark at their endpoints~\cite{Green_Schwarz_Witten_2012}, while baryons can be described by quark-diquark configurations~\cite{Fujimoto:2025trl}. The quantization of string excitations leads to an exponentially increasing density of states, which for open and closed strings in four spacetime dimensions asymptotically has the form
\begin{equation}
    \rho_{\rm op}(E) =
    \frac{\sqrt{2\pi}}{6T_H}
    \left(\frac{E}{T_H}\right)^{-3/2}
    e^{E/T_H}
\qquad \textrm{and} \qquad
    \rho_{\rm cl}(E) =
    \frac{1}{T_H}\frac{2\pi}{3}
    \left(\frac{E}{T_H}\right)^{-4}
    e^{E/T_H},
    \label{eq:stringspectrum}
\end{equation}
respectively. 
Here we identified the unique scale for string fluctuations, given in terms of the string tension,
as the Hagedorn temperature $T_H$, {\it i.e.}
$T_H=\sqrt{3\sigma/2\pi}$. 

\begin{figure}
  \centering
    \begin{minipage}{0.327\textwidth}
      \includegraphics[width=1\linewidth]{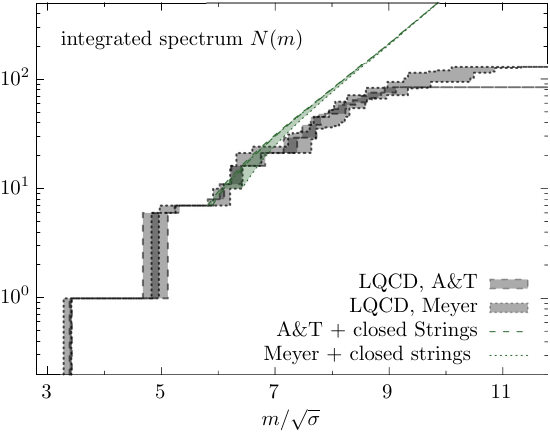}
    \end{minipage}
    \begin{minipage}{0.327\textwidth}
      \includegraphics[width=1\linewidth]{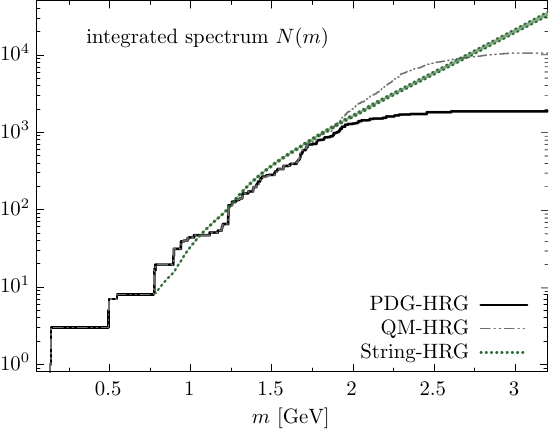}
    \end{minipage}
    \begin{minipage}{0.327\textwidth}
      \includegraphics[width=1\linewidth]{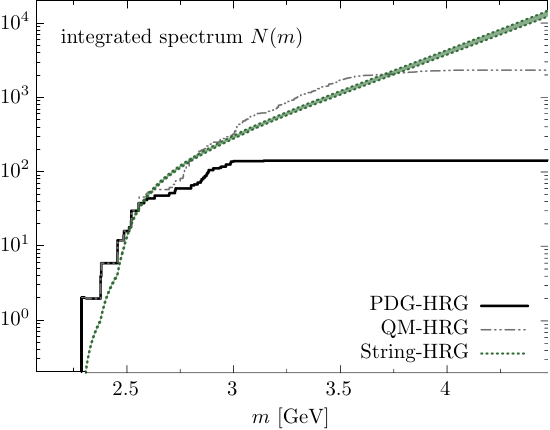}
    \end{minipage}
    \caption{
    \textit{\it Left:}
    Continuum extrapolated cumulative glueball spectra from
    Refs.~\cite{Meyer:2004gx,Athenodorou:2020ani}, shown as functions of
    $m/\sqrt{\sigma}$. The black and gray bands reflect the reported uncertainties in the continuum-limit spectra. Green curves show the corresponding spectra from Refs.~\cite{Meyer:2004gx, Athenodorou:2020ani} supplemented by a closed-string Hagedorn tail. 
    \textit{\it Middle:} Cumulative light-hadron spectra from the PDG~\cite{ParticleDataGroup:2024cfk} (black solid line) and the quark model~\cite{Loring:2001ky,Ebert:2009ub} (gray dash-dotted line). The green dotted curve shows the continuous string spectrum constrained by lattice QCD thermodynamics in Ref.~\cite{Marczenko:2026drt}.
    \textit{\it Right:} The same as in {\it Middle} but for open-charm baryons.
    }
    \label{fig:chiBB_cumulant}
\end{figure}

An important feature of this spectrum is that its exponential growth is governed by the excitation energy of the string rather than the masses of the quarks at its endpoints. The latter determine the physical mass thresholds and contribute explicitly to the hadron mass $m$.
For hadrons with quark endpoints, we adopt a phenomenological prescription that separates quark-mass contributions from the string excitation energy, such that $E=m-\sum_f n_f m_f$, where $n_f$ counts the number of quarks of flavor $f$ with mass $m_f$ attached to the string endpoints. The physical masses of the lowest states determine the channel thresholds. This construction allows a common Hagedorn scale to be tested across different hadronic sectors and quark flavors~\cite{Marczenko:2025nhj,Marczenko:2026drt,Marczenko:2026yme}.

For the hadronic spectrum, the Nambu-Goldstone mesons $\pi$, $K$, and $\eta$ are retained explicitly, while the remaining states are represented by the open-string spectrum. The discrete spectrum in Eq.~\eqref{mpress} is thus replaced by
\begin{equation}
\rho_{\rm had}(m) =\sum_{i=\pi,K,\eta}d_i\delta(m-m_i)+\sum_r d_r\theta(m-m_r)\rho_{\rm op}\biggl(m - \sum_f n_{f,r}m_f\biggr)\; .
\label{eq:rho_had_string}
\end{equation}
Here, $r$ labels the channels with specified quantum numbers, and $d_r$ denotes the corresponding multiplicity. The channel-dependent onset $m_r$ is set by the lightest resonance state. For light mesons, this is the lowest non-Goldstone resonance; for baryon and heavy-flavor channels, it is the lowest state of the corresponding tower. The details of the assignments and multiplicities are specified in Refs.~\cite{Marczenko:2026drt,Marczenko:2026yme}.

In  \textbf{Figure~\ref{fig:chiBB_cumulant}}   we show the comparison of the string  with the discrete  mass spectrum  of glueballs, light hadrons and open  charm baryons through their  cumulative distributions,  
\begin{equation}
    N(m) = \int_0^m \dd m'\, \rho(m'),
\end{equation}
which counts the total number of degrees of freedom below mass $m$. 

\section{Lattice QCD and the phase diagram of strong-interaction matter}
\subsection{Lattice QCD}
Lattice QCD is a systematically improvable first-principles approach to QCD thermodynamics. 
The continuum Euclidean path integral, Eq.~\ref{eq:path}, is discretized by placing the fields on a hyper-cubic lattice with spacing $a$, temporal extent $N_\tau$, and spatial size $N_\sigma^3$, so that temperature and volume are $T = 1/(N_\tau a)$ and $V = (N_\sigma a)^3$. 
Gluon fields are encoded in SU(3) link variables $U_\nu(x) = \exp(ig a A_\nu)$, and expectation values of observables are computed by importance sampling of the Boltzmann weight $e^{-S_E}$, with $S_E=\int_0^{1/T}{\rm d}x_0\int_V {\rm d}^3x{\cal L}_E$ denoting the Euclidean action.
After integrating out the quark fields exactly, the partition function takes the form,
\begin{equation}
    \mathcal{Z} = \int \mathcal{D}U\; \prod_{f=1}^{n_f}\det M(U,m_f,\mu_f)\, e^{-S_{\rm YM}[U]},
    \label{eq:latZGC}
\end{equation}
where $S_{\rm YM}$ is the Yang-Mills gauge action (typically the Wilson plaquette action supplemented by Symanzik improvement terms) and 
$M(U,m_f,\mu_f)$ is the lattice Dirac operator, which aside from the dependence on the set of gauge field variables 
$U\equiv \{U_{\nu}(x)\}$ also explicitly depends on the quark masses $m_f$ and their chemical potentials $\mu_f$. 
The continuum limit is taken at fixed $T$ sending $N_\tau \to \infty$ while tuning the bare gauge coupling; extrapolation from $N_\tau = 4, 6, 8, 12, 16$ 
is standard practice, and state-of-the-art thermodynamics calculations, performed with physical light and strange quark mass values, usually use for the spatial lattice extent $N_\sigma= 4N_\tau$. Large aspect ratios $N_\sigma/N_\tau$
are needed when approaching the chiral limit by reducing
the quark mass ratio $H=m_\ell/m_s$.

The choice of fermion discretization shapes both the computational cost and the dominant systematic uncertainties. The principal options currently in use are:
\begin{itemize}
    \item \textbf{Staggered fermions} \cite{Kogut:1974ag} distribute the four components of the Dirac spinor across a $2^4$ hypercube, retaining a $U(1)$ remnant of chiral symmetry at finite $a$. 
    They are computationally cheapest by several orders of magnitude and are the dominant choice for large-scale thermodynamics calculations. 
    Non-integer numbers of quark flavors $n_f$ can be realized through rational approximations of appropriate powers of the fermion determinant (rooting), a procedure justified in the continuum limit. 
    The Highly Improved Staggered Quark (HISQ) \cite{Follana:2006rc} discretization scheme eliminates the leading tree-level \(\mathcal{O}(a^2)\) scaling violations in the quark dispersion relations. The residual scaling violations are shifted to loop-level \(\mathcal{O}(\alpha_s a^2)\) and higher-order terms like \(\mathcal{O}(a^4)\).
    \item \textbf{Wilson and clover-improved Wilson fermions} \cite{Wilson:1974sk,Sheikholeslami:1985ij} remove lattice doublers through a dimension-five derivative term, at the cost of breaking chiral symmetry explicitly at $O(a)$; an additive mass renormalization must be tuned to reproduce physical quark masses. Twisted-mass Wilson fermions provide automatic $O(a)$ improvement. 
    \item \textbf{Domain-wall and overlap fermions} \cite{Kaplan:1992bt,Shamir:1993zy,Neuberger:1997fp}
realize exact or near-exact chiral symmetry on the lattice through the Ginsparg-Wilson relation $\{D,\gamma_5\}=aD\gamma_5D$. Their computational cost is two to three orders of magnitude larger than in calculations with staggered fermions; so their use in lattice QCD thermodynamics is currently restricted to studies of chiral observables at selected values of the temperature. 
\end{itemize}
The agreement between staggered and Wilson/clover computations of bulk thermodynamics and the pseudo-critical temperature, $T_{pc}$, at the level of combined statistical and systematic uncertainties—provides strong evidence that discretization artifacts are under control in the continuum limit. In cases where residual tension remains -- for example in the analysis of universal critical scaling -- these complementary calculations motivate ongoing studies at finer lattice spacings and with alternative improved actions.

While lattice QCD is highly successful at vanishing chemical potential, $\vec{\mu}=0$, its application at finite chemical potential, $\vec{\mu}\ne 0$, is severely hampered by the infamous sign problem. 
In this regime, the fermion determinant in Eq.~\ref{eq:latZGC} becomes genuinely complex, rendering standard Monte Carlo methods, as routinely employed in lattice QCD, inapplicable due to the loss of a positive-definite probability measure.
Although novel algorithms with the potential to overcome the sign problem are being actively investigated, including approaches based on generative artificial neural networks and the extension of the configuration space to complex fields \cite{Aarts:2026uiu, Alexandru:2020wrj}, their applicability to QCD at finite density remains an active area of research. 
Consequently, current approaches to exploring the phase diagram at finite chemical potential still rely predominantly on extrapolation techniques,
most notably Taylor expansions around ($\vec{\mu}=0$) \cite{Gavai:2001fr,Allton:2002zi} and analytic continuation from simulations performed at imaginary chemical potential \cite{Lombardo:1999cz,deForcrand:2002hgr}.

\subsection{The QCD phase diagram}
At low temperature and density the spontaneous breaking of the exact chiral symmetry $\textrm{SU}(n_f)_L \times \textrm{SU}(n_f)_R \to \textrm{SU}(n_f)_V$ of QCD with $n_f$ massless quarks generates $n_f^2-1$ light pseudo-Nambu–Goldstone bosons, {\it i.e.} 3 pions
for $n_f=2$. 
They dominate the low-energy hadronic spectrum. 
Both properties, confinement and chiral symmetry breaking, are collective phenomena of the ground state that disappear when the temperature $T$ or baryon chemical potential $\mu_B$ becomes large enough. 
Mapping where and how these transitions occur, and establishing what phases of QCD matter exist in between, defines the QCD phase diagram.

In the chiral limit, the QCD transition becomes second order and exhibits universal critical behavior, which in the vicinity of $T_c$ leads to universal behavior of equilibrium thermodynamics. The assumed scale invariance dictates that the free energy density is composed of a singular and a regular part $f(T,H,L)=f_{\textrm s}(T,H,L)
+ f_{\textrm reg}(T,H,L)$, where the state variables are temperature ($T$), external symmetry breaking field ($H$) and the length scale ($L$). The singular part is a generalized homogeneous function of the scaling fields ($t,h,l$), 
\begin{equation}
    f_{\textrm s}(t,h,l)=b^{-d}f_{\textrm s}(b^{y_t}t,b^{y_h}h,bl)\;\; , 
\end{equation}
where $d$ denotes the dimension of the thermodynamic system. The scaling fields,  
\begin{equation}
    t=t_0^{-1}\left(\frac{T-T_c}{T_c}+\kappa_2^B\hmu_B^2+\mathcal{O}(\hmu_B^4)\right)\;\;,\;\; h=\frac{H}{H_0}=H_0^{-1}\frac{m_l}{m_s}
    \;\; ,\;\; l=\frac{L_0}{L}\;\; ,
    \label{eq:scaing_vaiables}
\end{equation}
parametrize deviations from the critical point at $(t,h,l)=(0,0,0)$.
The scaling dimensions $y_t=1/\nu$, $y_h=\beta\delta/\nu$ are related to universal critical exponents $\beta,\delta, \nu=\beta(1+\delta)/d$.
By fixing the arbitrary scale parameter $b$ to $b^{y_t}= t^{-1}$ or $b^{y_h}=h^{-1}$, one can eliminate one of the arguments of the free energy density. The latter choice leads to the scaling variables $z=t/h^{1/\beta\delta}$, $z_L=l/h^{\nu/\beta\delta}$ and a set of well-known universal scaling functions for the free energy density and its derivatives. 

The non-universal normalization constants $t_0,H_0,L_0$, as well as the chiral transition temperature $T_c$ and the curvature coefficient $\kappa_2^B$ must be determined by matching QCD with the universal theory. This can be achieved by using data from direct lattice QCD calculations \cite{Ding:2024sux} or continuum functional methods based on FRG and Dyson--Schwinger equations \cite{Fischer:2026vkc}. 

\subsubsection{The chiral phase transition temperature}
\begin{figure}
    \begin{minipage}[t]{0.46\textwidth}
       \includegraphics[width=0.99\textwidth]{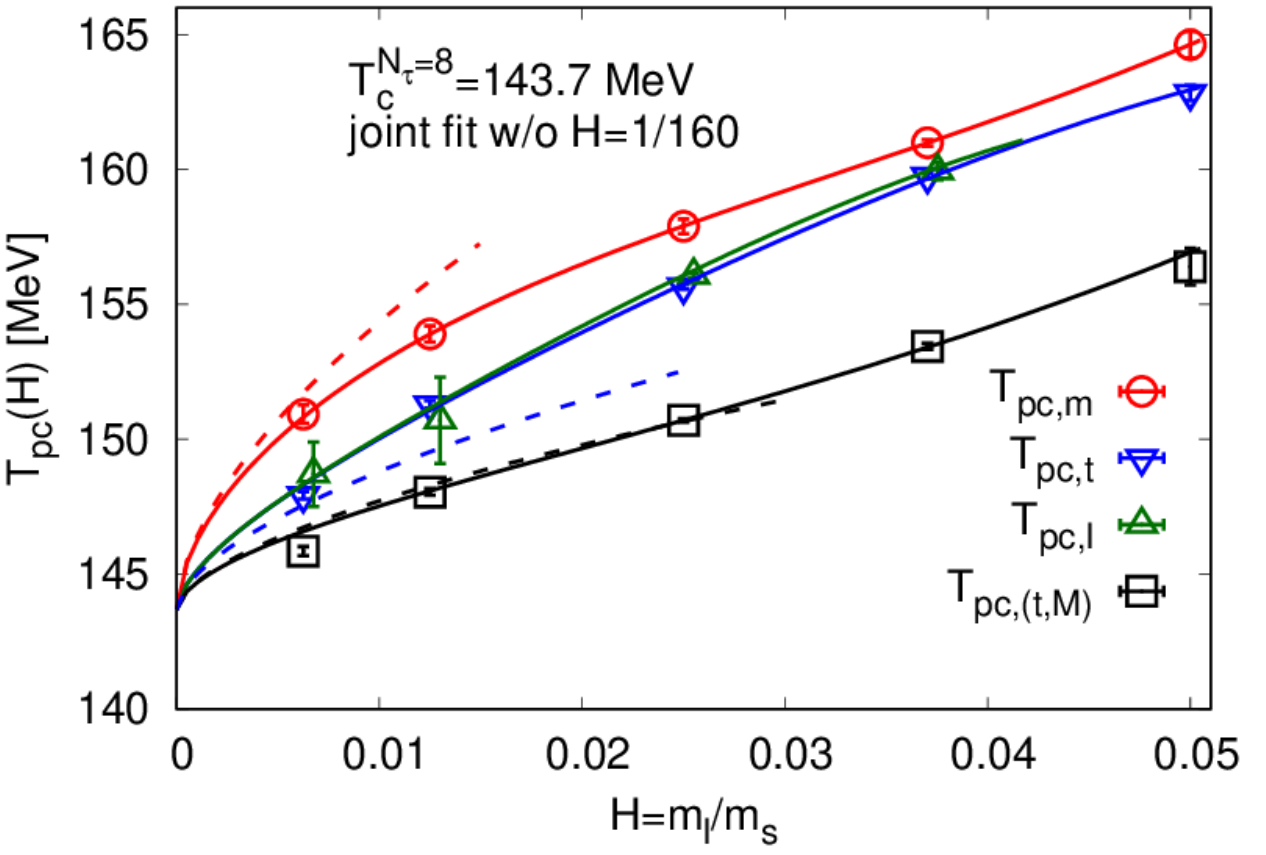}
    \end{minipage}
    \begin{minipage}[t]{0.50\textwidth}
         \includegraphics[width=0.99\textwidth]{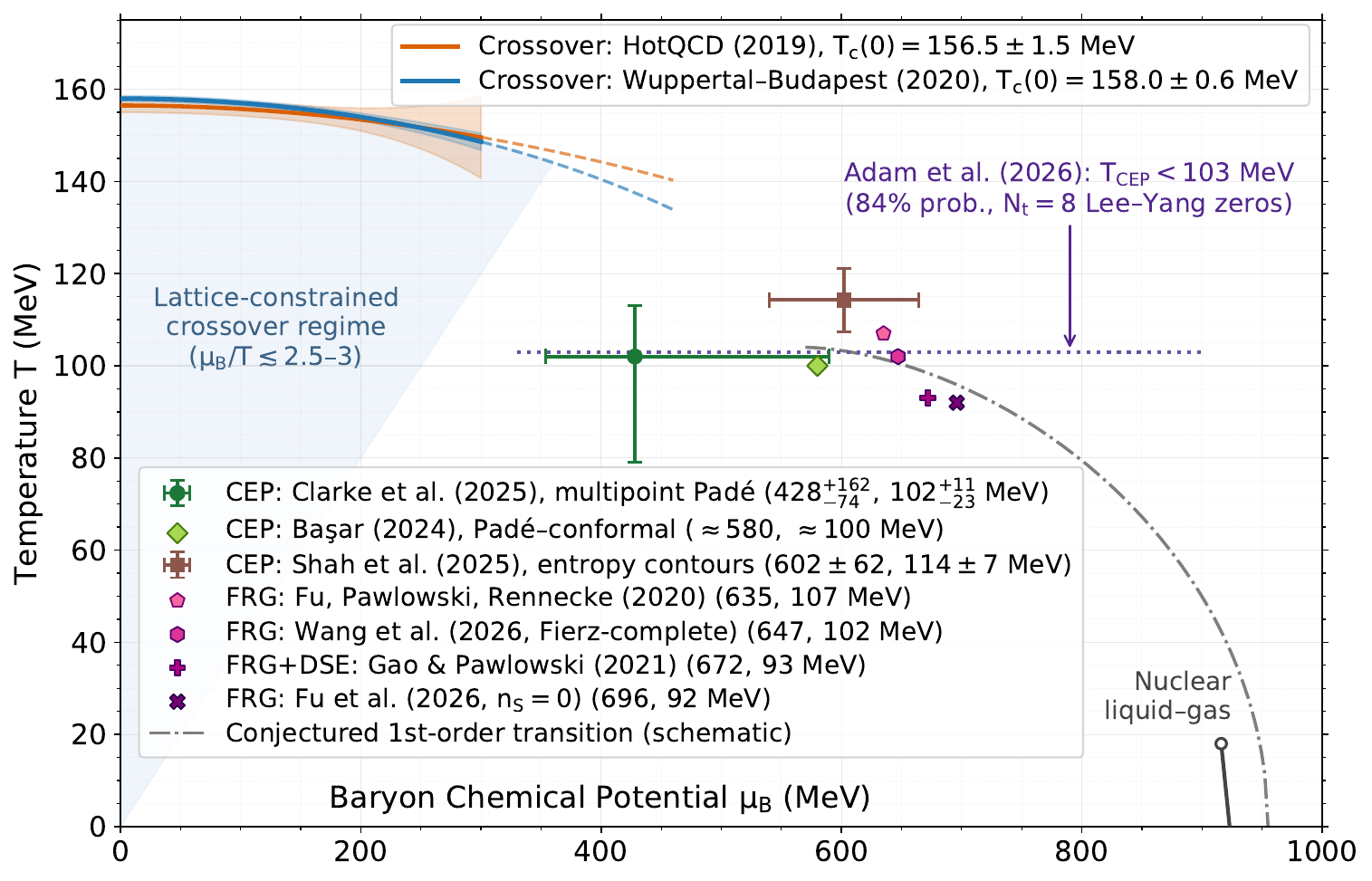}
    \end{minipage}
   \caption{
    {\it Left:} The chiral phase transition temperature in (2+1)-flavor QCD at $\vec{\mu}=0$ extracted from pseudo-critical temperatures $T_{pc}^0(H)$
    defined through various observables at non-vanishing light to strange quark mass ratios $H=m_\ell/m_s$ on lattices with temporal extent $N_\tau=8$. 
     {\it Right:} Lines of pseudo-critical temperature $T_{pc}(H=1/27,\mu_B,\infty)$ extracted from lattice QCD calculations for physical quark mass values, and recent lattice QCD and FRG results on the location of the QCD CEP.  
    }
    \label{fig:phases}
\end{figure}

The chiral susceptibility, as defined in Eq.~\ref{chiral-order-sus}, diverges as the critical point is approached. But also for non-vanishing $m_\ell$, away from the critical point, it exhibits a pronounced peak, which can be used to track the transition (crossover) as $m_l\to 0$. In particular, the peak position defines a pseudo-critical line and can be characterized by a constant scaling variable $z=z_X$. Asymptotically, the chiral transition temperature $T_c$ is reached as
\begin{equation}
    T_{pc}(H,\vec{\mu},L)=T_c(\vec{\mu})\left(1+\frac{z_X(z_L)}{z_0}H^{1/\beta\delta}\right)\; ,\, {\rm with}\;\;\; T_c(\vec{\mu})\equiv T_{pc}(0,\vec{\mu},\infty)\;\;,
\end{equation}
where $z_0=H_0^{1/\beta\delta}/t_0$ and  $z_X$ is given by the peak position of the corresponding scaling function for a given susceptibility and $L\equiv N_\sigma$. 
To define those susceptibilities, we first introduce three different versions of the renormalized chiral order parameter
as \begin{equation}
    M_l=\frac{m_s}{f_K^4}\left<\bar\psi\psi\right>_l\; ,\quad M_{\textrm sub}=M_l-2H\frac{m_s}{f_K^4}\left<\bar\psi\psi\right>_s\; ,\quad
    M=M_l-H\frac{m_s^2}{f_K^4}\chi_m^l\;\; ,
\end{equation}
where we remove multiplicative divergencies by multiplying the light quark chiral condensate
with the strange quark mass. Furthermore, we divide by 
the fourth power of kaon decay constant ($f_K$)
to make the observables dimensionless. In $M_{\textrm sub}$ and $M$ we further remove additive divergencies by subtracting an appropriate fraction of the strange chiral condensate or the light chiral susceptibility. The latter definition has the advantage that its corresponding 
pseudo-critical line has a weaker quark mass dependence and also eliminates the leading-order regular contributions in the quark mass. From here we define the susceptibilities 
\begin{equation}
    \chi_m=\left(\frac{\partial}{\partial m_u}+\frac{\partial}{\partial m_d}\right) M_{\textrm sub}\; ,\quad
    \chi_t=-\frac{\partial M_l}{\partial T}\; ,\quad
  \chi_l=\frac{\partial M_l}{\partial \mu_l^2}\; ,\quad
  \chi_{(t,M)}=-\frac{\partial M}{\partial T} \; .
\end{equation}
The maxima of the
corresponding scaling functions define $z_X$, with $X=m, t, l, (t,M)$.  We also note that $z_t(0)=z_l(0)$, as both susceptibilities are proportional to $\partial M_l/\partial t$. The universal $z$-values obtained from the 3d, $O(2)$ scaling functions, as appropriate for staggered fermions at finite lattice spacing, are $z_m=1.67(1)$, $z_t=z_l=0.80(1)$ and $z_{(t,M)}=0.63(1)$ \cite{Ding:2024sux}. In \textbf{Figure~\ref{fig:phases}} ({\it left}), we show lattice QCD results for the different 
pseudo-critical temperatures as function of the quark mass ratio $H=m_l/m_s$, obtained from calculations using the HISQ
discretization scheme 
on $N_\tau=8$ lattices \cite{Ding:2024sux}. The corresponding asymptotic behavior is indicated by the dashed lines. Solid lines are given by a combined fit to the data including sub-leading singular and regular terms. 
On lattices with temporal extent $N_\tau=8$ the fit yields a chiral transition temperature of $T_c^{0, N_\tau=8}=143.7$ MeV, which decreases in the continuum limit to $T_c^0=132^{+3}_{-6}$ MeV \cite{HotQCD:2019xnw}\footnote{Here we introduced the notation $T_c^0\equiv T_c(\vec{\mu}=0)$ and we will also use the notation $T_{pc}^0\equiv T_{pc}(H=1/27,\vec{\mu}=\vec{0},L=\infty)$ for the pseudo-critical temperature at physical values of the quark masses.}. 
We observe that different definitions of the pseudo-critical temperature differ by almost 10 MeV close to the physical quark mass ratio $H=m_\ell/m_s=1/27$. 
Lattice QCD determinations of $T_c^0$ performed with twisted mass Wilson fermions \cite{Kotov:2021rah} agree well with this result. 
Analytic calculations, using FRG \cite{Gao:2021vsf} and 
Dyson-Schwinger \cite{Bernhardt:2023hpr} approaches, typically find about 10\% larger values for  $T_c^0$. 

\subsubsection{The curvature coefficient $\kappa_2^B$}
Given the definition of the temperature-like scaling variable in Eq.~\ref{eq:scaing_vaiables}, we can use different variants of the mixed susceptibility to obtain the curvature coefficient $\kappa_2^B$; in particular, the expression $\lim_{m_l\to 0} \chi_l/\chi_t$ projects onto the coupling $\kappa_2^l$. Using relations between flavor chemical potentials $\mu_f$ and chemical potentials of hadronic charges, we determine the curvature coefficient for
 (i) vanishing strangeness chemical potential, $\mu_S = 0$, (ii) along the strangeness neutral line, $n_S = 0$, and (iii) for vanishing strange quark chemical potential, $\mu_s=0$. We find the hierarchy 
\begin{equation}
    \kappa_2^B\equiv\kappa_2^{B,\mu_S =0} > \kappa_2^{B,n_S =0} >
    \kappa_2^{B,\mu_s=0}\;,
\end{equation}
with $\kappa_2^B = 0.015(1)$, $\kappa_2^{B,n_S =0} =0.893(35) \kappa_2^B$ and $\kappa_2^{B,\mu_s=0} = 0.968(23) \kappa_2^{B,n_S =0}$. The most relevant for comparisons with
the conditions realized in HIC is the curvature in strangeness neutral ($n_S=0$) matter with a net-electric charge to net-baryon number ratio $n_Q/n_B=0.4$. In this case, the
curvature coefficients have been obtained as $\kappa_2^B=0.012(4)$ \cite{HotQCD:2018pds}.

\subsubsection{The chiral critical point}
The most important landmark in the QCD phase diagram is the QCD critical endpoint (CEP). The Taylor series of pressure can, in principle, be used to estimate the location of a phase transition point with the radius of convergence  
of the Taylor series. Standard methods are ratio estimators of consecutive expansion coefficients,
\begin{equation}
    \rho=\lim_{n\to\infty} \sqrt{|r_n|}, \quad \textrm{with}\quad r_n= (n+2)(n+1) \chi_n^B/\chi_{n+2}^B \; .
    \label{eq:radius_of_convergence}
\end{equation}
More advanced methods such as the Mercer-Roberts estimator and Pad\'e approximants \cite{Bollweg:2022rps} improve the estimation of $\rho$ and, 
in addition, can also be used to estimate its complex phase. 
Only when this phase vanishes, the radius of convergence determines the location of a phase transition point, $\rho\equiv \hat\mu_B^{crit}$.
Unfortunately, the numerical results on the expansion coefficients are limited to rather low orders (usually $n\le8$) and the statistical errors grow rapidly with $n$, which makes it impractical to take the limit $n\to\infty$ as required in Eq.~\ref{eq:radius_of_convergence}. Nonetheless,
these estimates constrain the location of a possibly existing CEP to the region $T\le 135$~MeV and 
$\mu_B>300$~MeV.

It is tempting to associate the singularities that restrict the Taylor expansion with the Lee-Yang edge singularity in the complex plane of the scaling field $z$ \cite{Dimopoulos:2021vrk}.  
Using the well-established scaling behavior of the Lee-Yang zero, it is possible to extrapolate the complex singularities to the real domain, as the temperature is reduced towards the critical temperature $T\searrow T_{CEP}$\cite{Clarke:2024ugt, Basar:2023nkp, Adam:2025phc}. An additional difficulty for the scaling analysis at $\mu_B>0$ is the fact that the scaling variables $t,h$ are unknown and that a mixing between $T$ and $\mu_B$ must be considered. In the ultimate vicinity of the CEP this reduces to a linear mixing \cite{PhysRevA.8.472},
\begin{align}
    t&=\alpha_t(T-T_{\mathrm CEP})+\beta_t(\mu_B-\mu_B^{CEP}) \; , \\
    h&=\alpha_h(T-T_{\mathrm CEP})+\beta_h(\mu_B-\mu_B^{CEP}) \; ,
\end{align}
with mixing parameter $\alpha_{t,h}$ and $\beta_{t,h}$. Using a multi-point Pad\'e approximation of $\chi_1^B$ and $\chi_2^B$ -- trading higher-order cumulants by multiple expansion points at imaginary chemical potential -- an estimate for the CEP is obtained on $N_\tau=6$ lattices as $(\mu_B^{\mathrm CEP}, T_{\mathrm CEP})=(428^{+162}_{-74}, 102^{+11}_{-23})$ MeV \cite{Clarke:2024ugt}.
This result is consistent with a conformal Pad\'e analysis based on the Taylor expansion coefficients about $\mu_B=0$ at $N_\tau=8$, which gives $\approx (580,100)$ MeV \cite{Basar:2023nkp}, and with a constraint obtained by Lee-Yang scaling of $T_{CEP}<103$ MeV (with a probability of 84\%) \cite{Adam:2025phc}. 

A complementary strategy, proposed in Refs.~\cite{Shah:2024img,Borsanyi:2025dyp}, 
avoids direct expansion of the pressure and instead follows lines of constant entropy density 
$s(T,\mu_B)=s_0$ in the $(T,\mu_B)$ plane. Fixing $s_0$ by its value at $\mu_B=0$, 
these contours are parametrized as $T_s(\mu_B;T_0)\simeq T_0+\tfrac{1}{2}\alpha_2(T_0)\,\mu_B^2+\dots$, 
with $T_0$ the temperature at which $s(T_0,0)=s_0$ and $\alpha_2$ fixed by 
$\chi_2^B$ and the temperature derivative of $s$ at $\mu_B=0$. 
In the presence of a first-order transition, the continuation of $s$ becomes multi-valued, 
so contours with different $T_0$ must cross at the critical point, where 
$(\partial T/\partial s)_{\mu_B}=0$ and $(\partial^2 T/\partial s^2)_{\mu_B}=0$. 
These conditions hold both in mean-field theory and in the 3D Ising universality class. 
Unlike a truncated Taylor series of the pressure, which is analytic and thus cannot reproduce 
crossings or reach the singularity that limits its convergence, the contour construction 
can signal the critical point from lattice input at $\mu_B=0$ alone. 
Applied at $\mathcal{O}(\mu_B^2)$ to continuum lattice data, it yields 
$(T_{\rm CEP},\mu_B^{\rm CEP})\simeq(114\pm 7,\,602\pm 62)$~MeV~\cite{Shah:2024img}, 
while an analysis based on imaginary-$\mu_B$ extrapolation finds no critical point 
below $\mu_B\simeq 450$~MeV~\cite{Borsanyi:2025dyp}. 
The quoted uncertainties reflect lattice input only and do not include the truncation error.

The current lattice QCD constraints on the location of the CEP are shown in \textbf{Figure}~\ref{fig:phases} (right), together with results from FRG and Dyson-Schwinger calculations \cite{Fu:2019hdw, Wang:2026xwa, Gao:2020fbl, Fu:2026qnl}. It is a promising observation that all results cluster in the same region of the phase diagram. 

\section{Chiral Transition and Deconfinement}

Aside from establishing the pseudo-critical boundaries between the low and high 
temperature/density regimes of QCD and understanding universal aspects of the chiral 
phase transition, which reflect the breaking and restoration of global symmetries of
QCD, it is of great importance for our understanding of the QCD phase diagram
to explore the nature of fundamental degrees of freedom that drive the occurrence 
of the QCD phase transition and largely define the properties of thermodynamics
in the low and high temperature/density regimes of strong-interaction matter. 
This is also of great importance for phenomenological model building that helps to 
analyze and interpret results obtained in ultra-relativistic heavy-ion experiments. 

Since the early days of studies of QCD thermodynamics the
concept of a confinement-deconfinement transition on the one hand \cite{Cabibbo:1975ig} and the
symmetry-driven occurrence of a chiral phase transition on the other hand \cite{Pisarski:1983ms}
have been discussed. The question of to what extent these transitions
coincide and whether deconfinement as such is a smooth process
or a genuine phase transition remains to be under discussion.

In the focus of the analysis of confinement-deconfinement aspects of
the thermodynamics of strong-interaction matter are the questions
(i) what happens to hadronic bound states in the vicinity of the chiral
phase transition, (ii) is there any evidence for the liberation of fundamental
partonic degrees of freedom at or close to the chiral phase transition?
We will address these two questions in the following sub-sections.

\subsection{Equation of state and degrees of freedom}

\begin{figure}
    \begin{minipage}{0.52\textwidth}\includegraphics[width=1.0\textwidth]{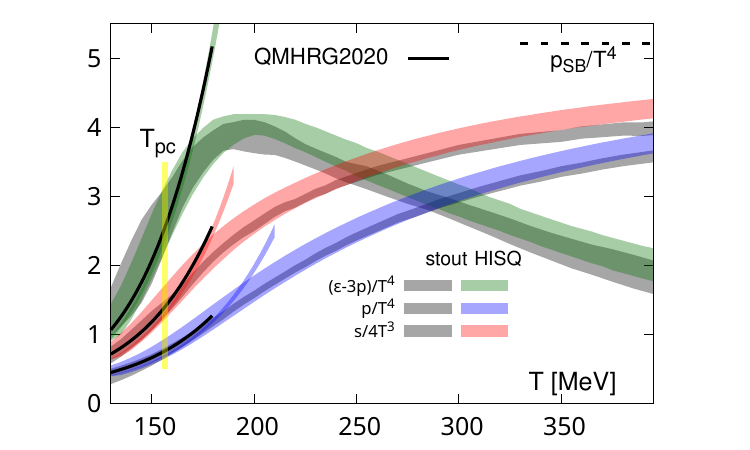}
     \end{minipage}
         \begin{minipage}{0.52\textwidth}\vspace{-0.4cm}\includegraphics[width=1.0\textwidth]{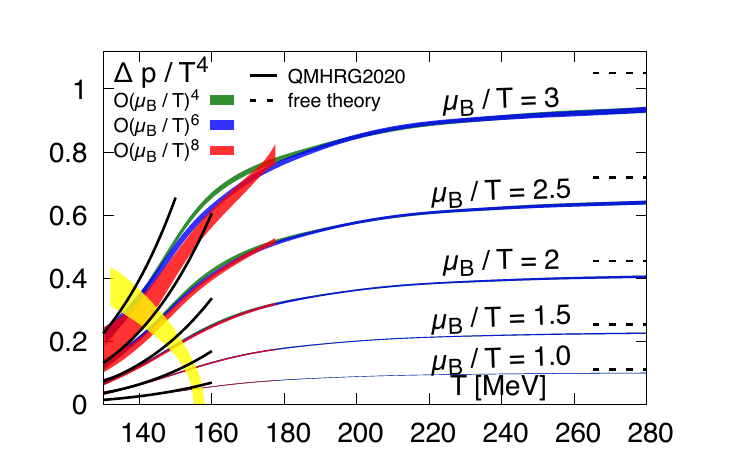}
    \end{minipage}
\caption{{\it Left:} Equation of state for vanishing chemical potentials obtained from
lattice QCD calculations in (2+1)-flavor QCD \cite{Bazavov:2014pvz}. 
Solid black lines show results from HRG model calculations using the QMHRG2020 list of resonances.
The colored bands, including these lines, are obtained from HRG model calculations where the additional
(missing) resonances are described through a spectrum obtained from string models \cite{Marczenko:2025nhj, Marczenko:2026drt, Marczenko:2026yme}. 
{\it Right:} Contribution to the pressure for several values of $\mu_B/T$ \cite{Bollweg:2022fqq}.
The yellow bands show the pseudo-critical temperature $T_{pc}(\hat{\mu}_B)$.
}
   \label{fig:EoS}
   \end{figure}

The change in degrees of freedom in the vicinity of the pseudo-critical temperature
in QCD at nonzero temperature and density is clearly visible in the $(T,\mu_B)$-dependence
of bulk thermodynamic observables. At $\vec{\mu}=\vec{0}$ they show that hadron resonances are 
the dominant degrees of freedom in strong-interaction matter below 
$T_{pc}^0=(156.5\pm 1.5)$~MeV \cite{HotQCD:2018pds}. Above $T_{pc}^0$ the bulk thermodynamic
observables as well as various conserved-charge fluctuation observables provide evidence for the appearance of quasi-particles carrying
the quantum numbers of quarks. These new degrees of freedom dominate thermodynamic properties
of the medium already at $T\simeq 1.5 T_{pc}^0$ and approach ideal gas behavior at large 
temperatures. We give some evidence for this behavior in \textbf{Figure~\ref{fig:EoS}}.
The left panel of this figure shows the dimensionless pressure ($\hat{p}$), entropy density ($\hat{s}$) and trace anomaly ($\hat{\epsilon} -3 \hat{p}$), 
calculated in (2+1)-flavor QCD at $\vec{\mu}=0$ \cite{Borsanyi:2013bia,Bazavov:2014pvz}.  These continuum
extrapolated results are compared to HRG-model calculations at low temperature and the non-interacting 
3-flavor massless quark-gluon gas at high temperature. 
In the former case results are based on HRG-model calculations, which utilize the QMHRG2020 list of resonances (black lines)
and string-HRG model calculations (colored lines), respectively.
Including the so-called missing resonances \cite{Bazavov:2014xya,ManLo:2016pgd}  through either of these hadron spectra
provides a fairly good description of the bulk thermodynamics
of $(2+1)$-flavor QCD below the pseudo-critical temperature $T_{pc}^0$. This also underlines that
the S-matrix approach, combined with the concept of a Hagedorn resonance spectrum, provides a proper 
description of the interactions in a strongly interacting medium described by QCD below $T_{pc}^0$. 
\begin{marginnote}[]
\entry{(2+1)-flavor QCD}{QCD with 2 mass- degenerate light up and down quarks and a strange quark with its physical mass value.}
\end{marginnote}

In the infinite temperature limit
bulk thermodynamic observables approach the ideal gas limit. However, deviations from this asymptotic
behavior remain large up to $T\simeq (2-3) T_{pc}^0$. In this temperature range, resummed perturbative
calculations performed in the Hard Thermal Loop (HTL) \cite{Haque:2014rua} and Electrostatic QCD (EQCD) \cite{Laine:2006cp} schemes
provide a good description of the lattice QCD results.

The contribution $\Delta p =p(T,\mu_B)-p(T,0)$ to the total pressure, arising at $\hmu_B>0$, is shown in the right panel of \textbf{Figure~\ref{fig:EoS}}. With increasing  $\hat{\mu}_B$, the difference between QCD and HRG-model results
starts to become sizeable at lower temperatures
\cite{Bollweg:2022fqq}, suggesting that residual in-medium interactions become relevant earlier due
to the increased contribution of baryons. The onset of the differences between QCD and HRG 
model calculations is consistent with the $\hat{\mu}_B$-dependence of the pseudo-critical 
temperature,
\cite{DElia:2018fjp,HotQCD:2018pds,Borsanyi:2020fev},
\begin{equation}
    \Tpc(\hmu_B)=\Tpc^0 \left( 1-\kappa_2^{B,f}\hmu_B^2 +{\cal O}(\hmu_B^4)
    \right)\;\;.
    \label{TpcmuB}
\end{equation}
which is shown as a yellow band in \textbf{Figure \ref{fig:EoS}}~({\it right}).
We used $T_{pc}^0=156.5(1.5)$~MeV and $\kappa_2^{B,f}=0.012(4)$ denoting the
curvature coefficient of the pseudo-critical line in strangeness-neutral ($n_S=0$), isospin-symmetric
($n_Q/n_B=0.5$) matter \cite{Bollweg:2022fqq,DElia:2018fjp}.

\begin{marginnote}[]
\entry{strangeness-neutral matter}{Strong-interaction matter with equal number of strange and anti-strange quarks.}
\entry{isospin-symmetric matter}{Strong-interaction matter with equal number of up and down quarks.}
\end{marginnote}

It is notable that the shift of the pseudo-critical temperature, $\Tpc (\hmu_B)$, 
to smaller values that arises with  increasing $\hat{\mu}_B$ counteracts the increase of energy density and pressure
to the extent that bulk thermodynamics shows only a small dependence on $\hmu_B$ at  $\Tpc (\hmu_B)$.
E.g. one finds for the energy density \cite{Bollweg:2022fqq} at the pseudo-critical temperature $T_{pc}(\hmu_B)$,

\begin{equation}
    \epsilon(T_{\rm pc}(\hmu_B)) =
    \begin{cases}
    370(40)(30)~{\rm MeV/fm^3}\; ,\; \hmu_B=0 \\
    330(28)(53)~{\rm MeV/fm^3} \; ,\; \hmu_B=2.5
    \end{cases}
    \;\; .
    \label{e-QCD}
\end{equation}
Here the first error reflects the statistical error in $\epsilon/T^4$ at $\Tpc(\hmu_B)$ and the second 
error is the systematic uncertainty  arising from the current statistical and systematic errors on $\Tpc(\hmu_B)$ \cite{DElia:2018fjp,HotQCD:2018pds,Borsanyi:2020fev},
The energy density at the pseudo-critical temperature agrees well with a characteristic
energy density of hadrons, e.g. the nucleon energy density $\epsilon_N=m_N/V_N\simeq 380$~MeV/fm$^3$,
with a nucleon of mass $m_N\simeq 940$~MeV and a charge radius $r_p=0.84$~fm \cite{Maisenbacher:2026nau}
but is (2-3) times larger than the nuclear saturation density $\epsilon_{ns}\simeq m_N\rho_{ns}\simeq 150 {\rm MeV/fm}^3$,
with $\rho_{ns}=0.16/{\rm fm}^3$.

\begin{figure}
\includegraphics[width=\typewidth]{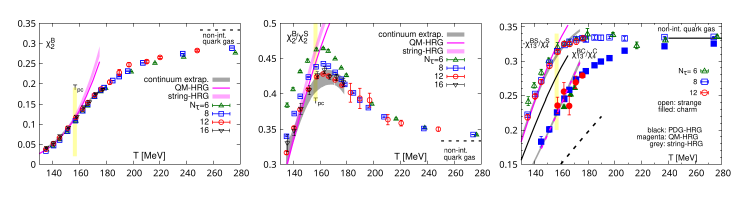}
\caption{{\it Left:} Net-baryon number fluctuations versus temperature at $\hat{\mu}_B=0$. 
{\it Middle:} The ratio of net-baryon and net-strangeness number fluctuations.  
{\it Right:} Ratio of fourth-order cumulants $\chi_{13}^{BX}/\chi_4^X$ for $X=S$ (strangeness) and C (charm), 
respectively.
The low-temperature results shown in the left and middle figures are compared to
HRG-model calculations using the QMHRG2020 hadron list 
\cite{Bazavov:2014pvz} as well as the  HRG-model calculation utilizing low-lying resonances together 
with an open string spectrum~\cite{Marczenko:2026yme}. In the right-hand figure, HRG model calculations using 
QMHRG2024c \cite{Kaczmarek:2025dqt} are shown. 
In this figure, there are also results from the PDG-HRG model calculation.
}
   \label{fig:fluctuations}
   \end{figure}

\subsection{Conserved charge fluctuations in the light and strange quark sectors}
Further insight into the relevant degrees of freedom at temperatures above $T_{pc}^0$ can be 
obtained from fluctuations of conserved charges and correlations between them \cite{Gottlieb:1987ac,Gavai:1989ce}. 
These are given by second- and higher-order cumulants
introduced in Eq.~\ref{suscept}. In \textbf{Figure~\ref{fig:fluctuations}} ({\it left}) and ({\it middle}) we show the 
fluctuations of net baryon number $\chi_2^B$ and the ratio of net-baryon and net-strangeness
number fluctuations, respectively. \textbf{Figure~\ref{fig:fluctuations}} ({\it right}) shows a ratio of fourth-order cumulants in the charm and strangeness sectors. These lattice QCD results are compared to
various HRG-model calculations at low temperature and results for a non-interacting quark gas at 
high temperature.
As can be seen, at low temperature lattice QCD calculations and 
HRG-model calculations using the QMHRG2020 \cite{Bazavov:2014pvz} and QMHRG2024c \cite{Kaczmarek:2025dqt} lists, respectively,  
as well as the open string hadron spectra \cite{Marczenko:2026yme} are in good agreement for all cumulants up to $T_{pc}^0$.
On the other hand, HRG model calculations using a hadron list based on experimentally observed hadrons only (PDG-HRG)
fail to describe the QCD results. This shows that so-called missing resonances are needed to reproduce correctly
the interacting hadron gas obtained in the form of a non-interacting hadron resonance gas from S-matrix calculations.

Above $T_{pc}^0$ differences between QCD and HRG-model calculations show up and rapidly increase. The lattice QCD results
for second- and fourth-order cumulants approach the corresponding non-interacting quark gas values and  show
good agreement with this value  above $T\simeq 1.5 T_{pc}^0$.
The relevance of degrees of freedom carrying quark quantum numbers is particularly apparent when looking, for instance, 
at the ratio of net-baryon and net-strangeness number fluctuations shown in \textbf{Figure~\ref{fig:fluctuations}} ({\it middle}). 
This ratio approaches the non-interacting quark gas value $1/3$, which arises from the 
baryon quantum number of quarks being $B=1/3$ and the strangeness quantum number being $S=-1$. The ratios of
fourth-order cumulants in
different flavor sectors, shown in \textbf{Figure~\ref{fig:fluctuations}} ({\it right}), both approach the value 
$1/3$, which arises from the baryon quantum number of quarks. These ratios 
agree with the non-interacting quark gas value within about 5\% for $T\simeq 1.5T_{pc}^0$. 
 
Finding in the charm sector $\chi_{13}^{BC}/\chi_4^C \simeq 1/3$ within 4\% already at $T\simeq 250$~MeV \cite{Kaczmarek:2025dqt} 
is particularly remarkable as due to the large charm quark mass the individual cumulants $\chi_{13}^{BC}$ and $\chi_4^C$ still differ 
from those of the non-interacting, massless gas value by more than an order of magnitude.  This result is quite natural, 
if at this temperature a single heavy 
excitation with baryon quantum number $B=1/3$ dominates the thermodynamics in the charmed sector. Obtaining
$\chi_{13}^{BC}/\chi_4^C\simeq 1/3$ for a medium that only contains excitations having integer baryon number, however,
would require quite some fine tuning.

\subsection{Conserved charge fluctuations in the heavy quark sector}

As discussed in the previous sub-sections, bulk thermodynamic observables like energy and entropy
densities as well as fluctuations of conserved light, strange and charm quark quantum numbers already provide evidence for the change 
of degrees of freedom that occurs in the vicinity of the pseudo-critical temperature $T_{pc}(\hmu_B)$. 
Further evidence for the appearance of 
quark degrees of freedom already at or close to $T_{pc}(\hmu_B)$ can be deduced from a more detailed
analysis of higher-order conserved charge fluctuations. Using combinations of fourth-order cumulants,  
$\chi_{ijk\ell}^{BQSC}$, one can construct an order parameter for the 
appearance of quasi-particles that carry non-integer quantum numbers \cite{Bazavov:2013dta,Bazavov:2014yba,Bazavov:2023xzm}. 
While this is not so straightforward in the 
light quark sector, as Fermi statistics makes derivatives with respect to chemical potential more
involved, it is easy in the heavy quark sector where Boltzmann statistics is a good approximation also 
for quarks, e.g. the charm quarks. Moreover, the baryon sector is easier to analyze as baryons with
more than one charm quark are too heavy to contribute significantly to thermodynamic observables.

\begin{figure}
\includegraphics[width=\typewidth]{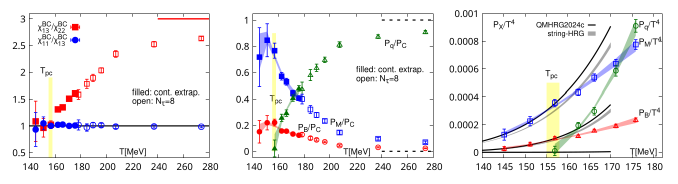}
 \caption{
    {\it Left:} The ratios $\chi_{13}^{BC}/\chi_{22}^{BC}$ and  $\chi_{11}^{BC}/\chi_{13}^{BC}$ as function of the temperature. The red solid line is the ideal charm quark gas limit of the ratio $\chi_{13}^{BC}/\chi_{22}^{BC}$ and the black line
    corresponds to  HRG model predictions for charmed baryons, which is close to unity as
    baryons with $|C|>1$ are exponentially suppressed (from \cite{Bazavov:2023xzm}).
    {\it Middle:} Partial charmed meson, charmed baryon and charm quark pressures normalized to the total open charm pressure
    $P_C=\chi_4^C$. Results are for $\vec{\mu}=0$ Data are
    taken from \cite{Kaczmarek:2025dqt}.
    The vertical yellow bands indicate the chiral crossover temperature with the corresponding uncertainty. The colored bands in the region
    $T<175$~MeV show continuum extrapolations. For larger temperatures only data for $N_\tau=8$ are shown.
    {\it Right:} Same as figure shown in the middle but restricted to a smaller temperature range and using  $T^4$ rather than $P_C$ for normalization. Also shown here as gray bands are
    results from string-HRG model calculations.
    }
    \label{fig:charm-cumulants}
\end{figure}

In \textbf{Figure~\ref{fig:charm-cumulants}} ({\it left}) we show 
ratios of second and fourth order cumulants projecting onto the charmed baryon sector.
The ratio $\chi_{11}^{BC}/\chi_{13}^{BC}$ equals unity for all temperatures, which on the
one hand shows that charmed baryons with $|C|>1$ are indeed exponentially suppressed and do
not contribute to thermodynamics. On the other hand it also shows that a possible charm quark
contribution in the high temperature region can be treated in Boltzmann approximation.
The appearance of non-integer charm quark degrees of freedom indeed is apparent from the
ratio $\chi_{13}^{BC}/\chi_{22}^{BC}$.  This ratio starts deviating from unity at $T\simeq T_{pc}^0$
and approaches $3$ at high temperatures, which is the expected value when the dominant degrees of
freedom have baryon number $1/3$. It is apparent that the transition region between these asymptotic
regimes ranges from $T\simeq T_{pc}^0$ to $T\simeq (1.5-2) T_{pc}^0$.

In Ref. \cite{Mukherjee:2015mxc} a quasi-particle model was proposed in which the partial pressure $P_C$ arising from open-charm hadrons as well as the charmed quark itself is written
in terms of the partial pressures of non-interacting charm quarks, charmed mesons and baryons:
\begin{equation}
\hat{P}_C(T,\vec{\mu})=\hat{P}_M^C(T,\vec{\mu})+\hat{P}_B^C(T,\vec{\mu})+\hat{P}_q^C(T,\vec{\mu}) \; . 
\label{eq:quasi} 
\end{equation}
Proxies for these partial pressures at $\vec{\mu}=0$ can
be expressed in terms of the generalized susceptibilities as \cite{Mukherjee:2015mxc}:
\begin{eqnarray}
        \hat{P}_{q}^{C}&=&9(\chi^{BC}_{13}-\chi^{BC}_{22})/2\; , 
        \label{eq:partial-quasiq}\\
        \hat{P}_{B}^{C}&=&(3\chi^{BC}_{22}-\chi^{BC}_{13})/2\; ,
        \label{eq:partial-quasiB}\\
        \hat{P}_{M}^{C}&=&\chi^{C}_{4}+3\chi^{BC}_{22}-4\chi^{BC}_{13} \; .
        \label{eq:partiwal-quasiM}
\end{eqnarray}
In \textbf{Figure~\ref{fig:charm-cumulants}}({\it middle}) we show for $\vec{\mu}=0$ the relative contributions
of these partial pressure components of the total partial charm pressure in the open charm sector. As 
can be seen the open charmed meson and baryon components persist above $T_{pc}^0$. However, their overall
contribution quickly decreases over the range $1\le T/T_{pc}^0< 1.5$. In this regime the partial charm 
quark contribution rises from zero to  $\sim80$\% of $P_C$. Absolute values for the partial charm pressure 
components are shown in \textbf{Figure~\ref{fig:charm-cumulants}} ({\it right}).  In this figure the lattice QCD
results are compared to HRG-model calculations using the QMHRG2024c particle list as well as the string-HRG
charmed hadron spectrum. As can be seen both calculations describe well the hadronic regime below $T_{pc}^0$.

\subsection{Spectral properties from hadron correlation functions}
The approximate restoration of chiral symmetry in QCD with its physical
light and heavy quark degrees of freedom has strong
consequences for the in-medium properties of hadrons. The masses 
of parity partners, which are quite different at low 
temperatures, will become (almost) degenerate close to $T_{pc}^0$. 
This feature is manifested in the structure of thermal two point functions 
for excitations with given quantum numbers,
\begin{equation}
G_H(\tau,\vec{x}) =
\langle J_H (\tau, \vec{x}) J_H^{\dagger} (0, \vec{0}) \rangle_T
\;\; ,
\label{eq:cor}
\end{equation}
where $J_H$ is a hadronic current, 
e.g. a mesonic current
$J_H (\tau,\vec{x}) =\bar{q}(\tau, \vec{x})\Gamma_H q(\tau, \vec{x})$,
which contain an appropriate combination of $\gamma$-matrices, $\Gamma_H$,
to fix the quantum numbers of a meson channel; {\it i.e.,} $\Gamma_H =
1$, $\gamma_5$, $\gamma_\mu$, $\gamma_\mu \gamma_5$ for scalar,
pseudo-scalar, vector and pseudo-vector channels, respectively. When 
approaching $T_{pc}^0$ not only the masses of parity partners but also the
entire correlation functions in different quantum-number channels become
(almost) degenerate. Properties of in-medium hadron correlation functions have 
been analyzed in lattice QCD calculations as well as various model calculations.
For a recent review and further reference we refer to 
\cite{Aarts:2023vsf,Torres-Rincon:2026rso}.

  \begin{figure} 
        \begin{minipage}{0.52\textwidth}\includegraphics[width=1.0\textwidth]{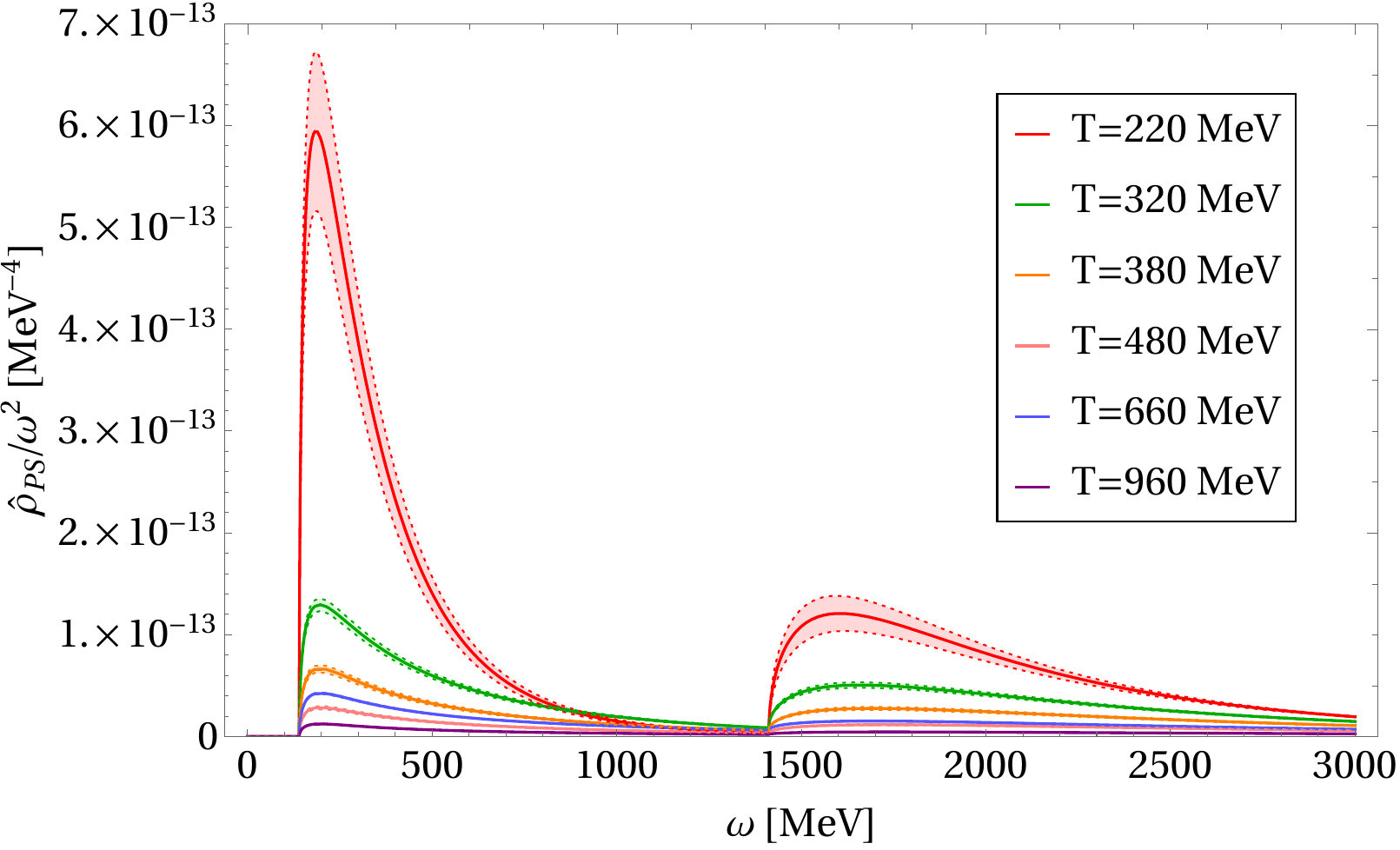}
     \end{minipage}
    \begin{minipage}{0.48\textwidth}\hspace{0.2cm}\includegraphics[width=1.0\textwidth]{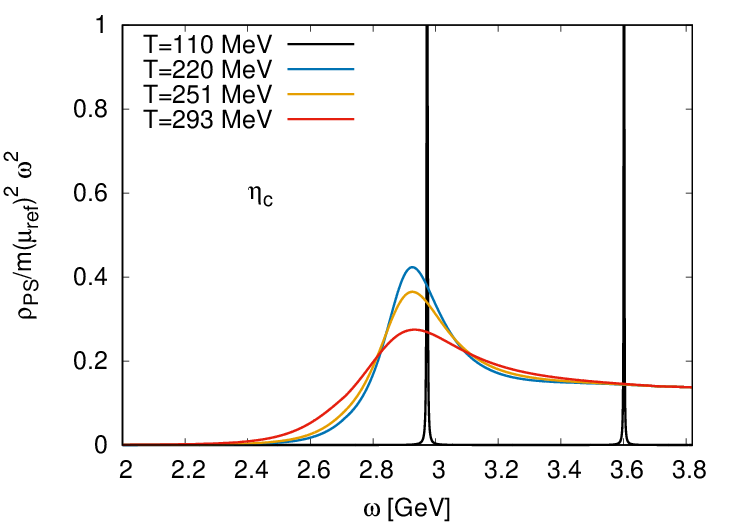}
    \end{minipage}
   \caption{
     {\it Left:} Normalized rescaled light quark ($\pi$) pseudo-scalar spectral function at several values of tem- peratures above $T_{pc}^0$ (from \cite{Lowdon:2022xcl}).
     {\it Right:} Normalized rescaled heavy quark ($\eta_c$) pseudo-scalar spec- tral function at several values of the temperature below (black lines) and
    above $T_{pc}^0$ (from \cite{Ali:2025iux}).
    }
    \label{fig:spectral}
\end{figure}

In lattice QCD calculations, one usually studies temporal
($G_H^T$), or spatial ($G_H^S$) correlators at fixed momentum 
$\vec p$ \cite{Karsch:2003jg},
\begin{eqnarray}
G^T_H(\tau, \vec p) &=& \int d^3x e^{i \vec{p}.\vec{x}} 
\langle J_H(\tau, \vec{x}) J_H(0,
\vec{0}) \rangle =
\int_{0}^{+\infty} d \omega\,
\sigma_H(p_0, \vec p) K_{M/B}(\omega,\tau)  \; \;  ,
\label{eq:temporal_corr} \\
G^S_H(z,\vec{0}) &=& \int_{- \infty}^{+\infty} \frac{d p_z}{2 \pi} \, e^{i p_z z} \,
\int_{-\infty}^{+\infty} d \omega\
\frac{\sigma_H(\omega, \vec 0 _\perp, p_z) }{\omega} \;\; ,
\label{eq:spatial_corr}
\end{eqnarray}
where 
$\sigma_H(\omega,\vec{p})$ denotes a spectral function for excitations in the quantum number channel $H$, 
which is the same for temporal and spatial correlation functions, and
the integration kernel $K_{M/B}(\omega, \tau)$ for meson ($M$) or 
baryon ($B$) correlation functions is given by,
\begin{equation}
    K_M(\omega, \tau) = 
        \frac{\cosh(\omega(\tau-1/2
T))}{\sinh(\omega/2 T)} \; , \;  \;\; {\rm and }\;\;
 K_B(\omega, \tau) =
\frac{\exp(\omega(\tau-1/2
T))}{\cosh(\omega/2 T)}   \; .
    \label{eq:kernel}
\end{equation}
Thermal in-medium modifications of hadronic bound states are manifested in spectral functions \cite{Ding:2012sp,Ali:2025iux,Bignell:2025ddh,Lowdon:2022xcl,Lowdon:2025ait}. Their determination
from lattice QCD calculations, however, is an ill-posed problem. Calculations
on lattices with finite temporal and spatial extent only provide information
on the correlation functions at a small, discrete set of Euclidean time ($\tau$) or
spatial $(z$) separations. One thus has to rely on statistical
approaches based on Bayesian methods (see e.g. \cite{DelDebbio:2024lwm} and references therein)
or even machine learning tools \cite{Kades:2019wtd} or use physics motivated ans\"atze like
perturbative calculation of spectral function that make use of non-perturbative
constraints arising in thermal field theories \cite{Lowdon:2022xcl,Lowdon:2022yct}.
This allows to determine spectral functions from
spatial correlation function, e.g. the spectral function of the pseudo-scalar meson
at finite temperature, shown in \textbf{Figure~\ref{fig:spectral}} (left)
or charmonium spectral functions \cite{Bala:2023iqu} as shown in \textbf{Figure~\ref{fig:spectral}} (right).

  \begin{figure} 
        \begin{minipage}{0.54\textwidth}\hspace{-1.1cm}\includegraphics[width=1.1\textwidth]{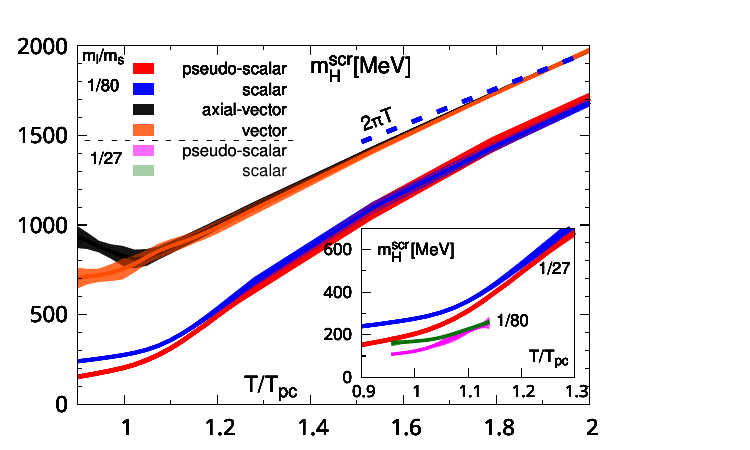}
     \end{minipage}
    \begin{minipage}{0.48\textwidth}\hspace{-2.6cm}\includegraphics[width=1.1\textwidth]{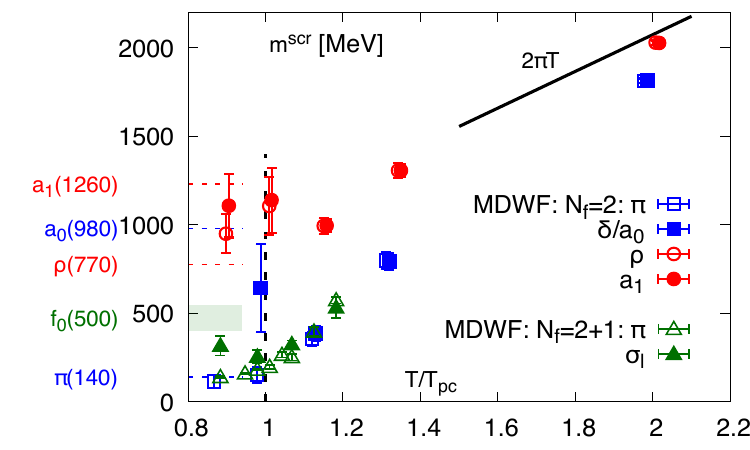}
    \end{minipage}
   \caption{
   {\it Left:} Continuum extrapolated mesonic screening masses ($m_H^{scr}$) from lattice QCD calculations with staggered fermions (HISQ) in (2+1)-flavor QCD  for 
   physical values of the light and strange quark masses \cite{Bazavov:2019www}. The inset shows a comparison of results 
   for pseudo-scalar and scalar $m_H^{scr}$ with physical ($m_l/m_s=1/27$) and lighter-than-physical ($m_l/m_s=1/80$) light quark masses
   \cite{Dentinger:2021khg, Dentinger:2021lju}.
   {\it Right:} Screening masses obtained from calculations with M\"obius Domain Wall fermions in 2-flavor QCD \cite{Aoki:2025mue}
   and (2+1)-flavor QCD \cite{Goswami:2027xxx} for $m_l/m_s=1/27$.
}
    \label{fig:screening}
\end{figure}

Direct information on the impact of chiral symmetry restoration on the lightest hadronic states that
contributes to the spectral function in a given quantum number channel $\Gamma$ can be obtained from
an analysis of the large distance behavior of correlation functions. So-called screening
masses $m_H^{\rm scr}$, can be extracted from the long-distance behavior of $G_H^S$. At
low temperatures, the screening masses agree with the pole masses determined from $G_H^T$. However, in particular,
when approaching $T_{pc}^0$, in-medium effects result in differences
between pole and screening masses, e.g., already for a stable hadron of mass $m_H$ with a spectral function
$\sigma_H(\omega,\vec{p})= c\ \delta(\omega -E(\vec{p}))$ deviations from the free particle dispersion relation,
$E(\vec{p})=\sqrt{m^2_H + A^2(T)\vec{p}^{ 2}}$ with $A(T)\ne 1$, lead to $m_H^{scr}=m_H/A(T)$ \cite{Hashimoto:1992np,Karsch:2003jg}.

The approximate restoration of the $SU(2)_L\times SU(2)_R$ chiral symmetry at $T_{pc}$ leads to a strong
$T$-dependence of in-medium screening masses. The correlation functions of parity partners in mesonic 
as well as baryonic quantum number channels \cite{Aarts:2017rrl} become (almost) degenerate at $T_{pc}^0$
and for $T\simeq 1.5 T_{pc}^0$ the screening masses agree with each other within statistical errors.
When approaching the chiral limit this degeneracy sets in closer to the chiral phase transition temperature
$T_c$. This is shown in \textbf{Figure~\ref{fig:screening}} ({\it left}). While for physical values of the light
quark masses, $m_\ell =m_s/27$, the scalar and pseudo-scalar screening 
masses become approximately degenerate at $T \simeq 1.3 T_c$ \cite{Bazavov:2019www}, for the smaller quark mass,
$m_\ell=m_s/80$, this is the case already for $T\simeq 1.1 T_c$ \cite{Dentinger:2021khg,Dentinger:2021lju}.

Although the splitting between pseudo-scalar and scalar meson screening masses at low temperature is clearly visible
in \textbf{Figure~\ref{fig:screening}} ({\it left}), it can be seen that the scalar mass actually does 
not correspond to the flavor non-singlet scalar meson, $a_0$, but rather reflects a two-pion threshold.
This is a well-known shortcoming of the staggered fermion discretization scheme, resulting from so-called taste symmetry 
violations\cite{Prelovsek:2005rf}. In order to better control the scalar meson and have a proper representation
of the scalar sector, distinguishing between the scalar non-singlet ($a_0$) and singlet ($\sigma$) mesons in lattice QCD 
calculations of screening as well as pole masses are performed using the MDWF formulation. 
In \textbf{Figure~\ref{fig:screening}} ({\it right})
some recent results from calculations in 2-flavor \cite{Aoki:2025mue} and (2+1)-flavor QCD \cite{Goswami:2027xxx} are shown.
Preliminary results from these calculations seem to suggest that the $\sigma$-meson ($f_0$) indeed will attain its zero 
temperature mass at low temperatures and becomes degenerate at or close to $T_{pc}^0$ with the pseudo-scalar screening mass,
reflecting the (approximate) restoration of the $SU(2)_L\times SU(2)_R$ chiral symmetry at $T_{pc}^0$.
The non-singlet scalar screening mass ($a_0$), on the other hand, still differs significantly from the pseudo-scalar screening mass,
indicating a still sizeable breaking of the $U(1)_A$ axial symmetry.

\section{QCD phase boundary from HIC data}

The properties of high-density QCD matter 
are also explored experimentally by investigating collisions of heavy nuclei at different energies per colliding nucleon pair, $\sqrt {s_{NN}}$.  
A comprehensive dataset on hadron production yields has been collected in ultra-relativistic nucleus-nucleus collisions, starting at the AGS and SPS and, more recently, at RHIC and the LHC at BNL and CERN, respectively.    
Already in Au-Au collisions at $\sqrt {s_{NN}}=4.8$ GeV, the estimated initial energy density in the center of the fireball, $\epsilon_{i}\simeq 2 ~{\rm GeV/fm^3}$, exceeds the value at the QCD phase boundary, $\epsilon (T_{pc},\mu_B)\simeq 0.37 ~{\rm GeV/fm^3}$ from Eq. \ref{e-QCD}. This is even more pronounced at the LHC, where in Pb-Pb collisions at $\sqrt{s_{NN}}=2.76$ TeV, $\epsilon_{i}\simeq 15~{\rm GeV/fm^3}$. 
Furthermore, different flow  data and dynamical properties of the medium generated in HIC provide arguments  that the initial fireball is a QGP in local thermal equilibrium, which expands and cools down  
where it hadronizes to observed hadrons at a freeze-out temperature $T_f$ and chemical potential $\mu_B^f$ \cite{Braun-Munzinger:2015hba}
which  agree well with the pseudo-critical temperature $T_{pc}(\hmu_B)$ found in lattice QCD calculations \ref{TpcmuB}.

The HIC data provide information on the QCD phase structure, in particular through particle yields \cite{Andronic:2005yp,Andronic:2017pug} 
and their fluctuations \cite{Braun-Munzinger:2026krf}, which reflect thermodynamics of strong-interaction matter at the
time of particle freeze-out. 
While particle yields commonly are compared to HRG model calculations \cite{Andronic:2017pug} giving access to freeze-out parameters, {\it i.e.} 
$T_f$ and $\mu_B^f$, at the time of hadronization, net-proton number fluctuations and  their higher-order cumulants are generally compared to 
lattice QCD \cite{Bazavov:2020bjn} and FRG calculations \cite{Fu:2023lcm} for net baryon-number fluctuations.

\subsection{Conserved charge fluctuations on the pseudo-critical line}
Ratios of different order net-baryon number cumulants,
\begin{equation}
    R_{nm}^B(T,\mu_B) =\frac{\chi_n^B(T,\mu_B)}{\chi_m^B(T,\mu_B)} \; ,
\end{equation}
are intensive observables and thus are better suited for comparisons between theoretical calculations
and experimental data. Already for $\mu_B=0$ the cumulant ratio $R_{42}^B(T,0)$ 
shows the limitations of HRG model calculations at the pseudo-critical temperature. 
Irrespective of the hadron spectrum, HRG-model calculations give $R_{42}^B=1$, while lattice QCD calculations predict a value 
$R_{42}^B = 0.70(8)$ \cite{Bazavov:2020bjn} for strangeness neutral matter.
At non-vanishing $\mu_B$ the lattice QCD results for $R_{42}^B$ decrease further.
The ratio $R_{42}^B$ will diverge at a possibly existing CEP. FRG calculations provide some evidence for this \cite{Fu:2023lcm}.
Lattice QCD calculations would require higher-order Taylor series to perform resummations of the expansion, for instance through 
Pad\'e approximations \cite{Bollweg:2022rps}, in order to become sensitive to an expected minimum in $R_{42}^B$ followed by a rise beyond $R_{42}^B=1$.
HIC data obtained at low beam energies seem to find evidence for the existence of such a minimum \cite{STAR:2020tga,Friman:2025swg}. 

\begin{figure}
   \centering
    \begin{minipage}{0.407\textwidth}\includegraphics[width=1.\textwidth]{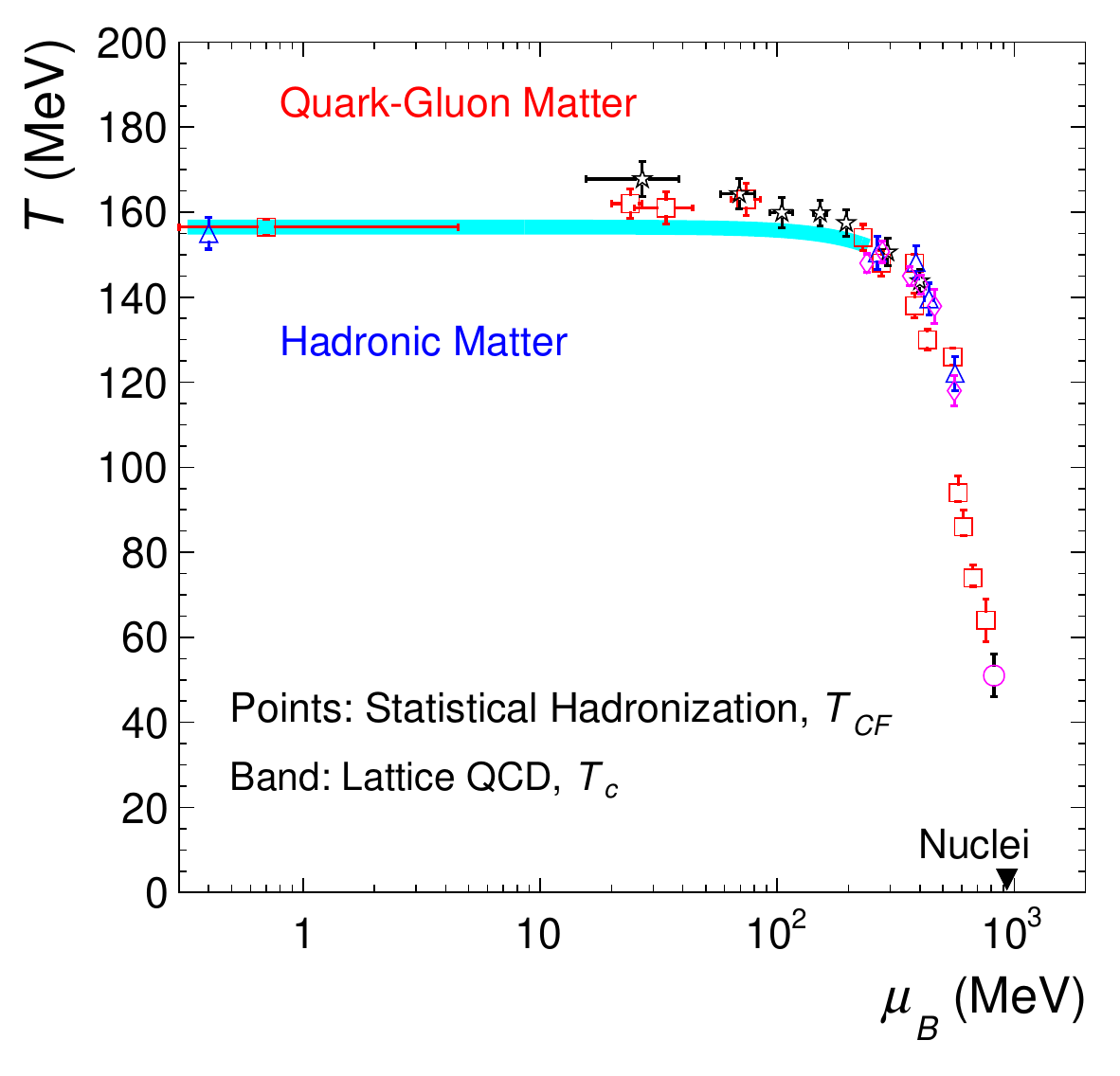}
     \end{minipage}
\begin{minipage}{0.556\textwidth}\vspace{-1.1cm}\hspace{-0.3cm}\includegraphics[width=1.\textwidth]{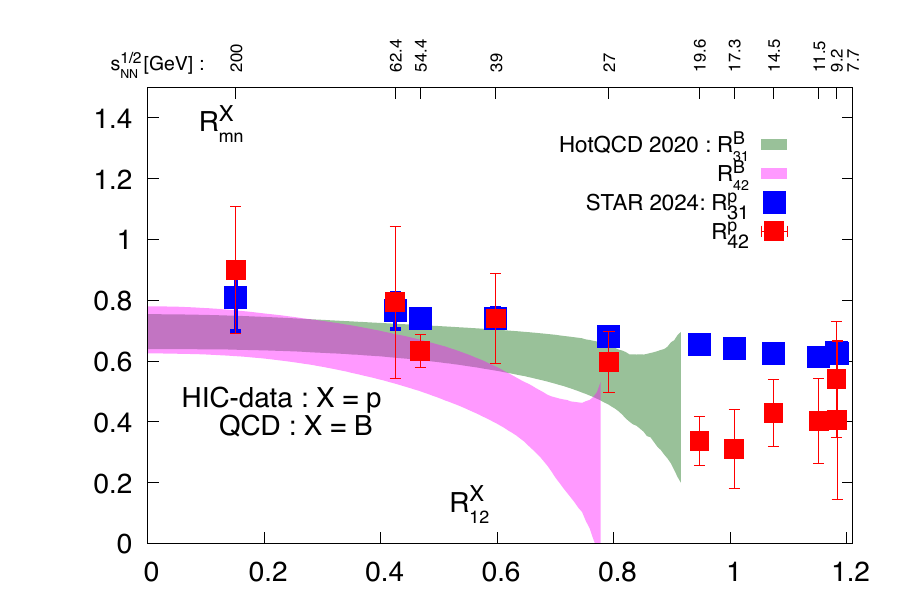}
    \end{minipage}
\caption{{\it Left:} 
Phase diagram of strongly interacting matter constructed from chemical freeze-out points for central HIC  at different energies \cite{Andronic:2017pug}, and 
compared with the chiral-crossover phase boundary de- termined in lattice QCD calculations,  shown as a band.
{\it Right:} Comparison of kurtosis ($R_{42}$) and skewness ($R_{31}$) ratios, calculated in (2+1)-flavor QCD from Taylor series expansions
on the pseudo-critical line of strangeness neutral matter \cite{Bazavov:2020bjn}, and HIC data for the corresponding net-proton number cumulant ratios 
obtained by the STAR Collaboration \cite{STAR:2025zdq}. The figure is taken from \cite{Goswami:2025wtj}. 
}
   \label{fig:HICEoS}
   \end{figure}

Results for the kurtosis ratio, $R_{42}^B(T,\mu_B)$, and the skewness ratio, $R_{31}^B(T,\mu_B)$, of net-baryon cumulants, obtained in lattice
QCD calculations on the pseudo-critical line \cite{Bazavov:2020bjn}, as well as the data on the corresponding net-proton number ratios measured by the STAR collaboration \cite{STAR:2025zdq} are shown 
in \textbf{Figure~\ref{fig:HICEoS}} ({\it right}). 
While the latter are generally considered to be a proxy for net-baryon number cumulant ratios, obviously special care is needed  \cite{Braun-Munzinger:2026krf,Koch_2026}. Net-charge conservation in HIC is exact and requires canonical ensemble calculations of charge fluctuations in a given experimental acceptance window \cite{Bzdak:2012an, Braun-Munzinger:2020jbk, Friman:2025swg}. This may differ from results obtained in lattice QCD calculations where charge conservation is implemented in the grand canonical ensemble.

\subsection{Determination of freeze-out conditions from particle yields}
As HRG thermodynamics provides a good approximation for the QCD equation of state in the hadronic phase,  the thermal origin of observed hadrons in HIC and its link to lattice QCD results can be verified by comparing experimental data with predictions of the HRG  model. 
In general, the multiplicity of particles originating from a thermal fireball 
depends on  $(T,\vec\mu)$ as thermal parameters and the fireball volume. In HIC, however, 
we are left with only $(T,\mu_B)$ and $V$ as free freeze-out  parameters. The values of  $(\mu_S,\mu_C)$ and $ \mu_Q$   are derived from the strangeness and charm neutrality conditions and the initial isospin anisotropy of the colliding nuclei, respectively \cite{Andronic:2005yp}. 

In a multi-component HRG of stable hadrons and resonances, the total average number  $\langle N_i\rangle$ of particle species $i$ 
measured in HIC experiments, is calculated from 
\begin{equation}
\label{yieldR}
\langle N_i\rangle
= \langle N_i\rangle^t + \sum_r \Gamma(r\rightarrow i) \langle N_r\rangle^{t}\;\; .  
\end{equation}
The first term is the primordial thermal average number of particles $i$. The second term describes the overall contribution from resonances decaying to particle $i$ with the corresponding decay branching,  $\Gamma(r\to i)$.
Consequently, when describing particle multiplicities in HIC within the above HRG model from Eq. \ref{yieldR}, which in the literature is  referred to 
as the Statistical Hadronization Model (SHM), one needs to fix only three freeze-out parameters: $T_f,\mu_B^f$  and $V_f$.

The HRG model has proven very successful in describing particle production in HIC \cite{Andronic:2017pug,Andronic:2026cdu}. Over a wide energy range from AGS through SPS, RHIC, and up to LHC, the measured particle yields in central Pb-Pb and Au-Au collisions,  closely follow the 
thermal-equilibrium populations of a HRG\cite{Andronic:2017pug,Andronic:2026cdu},  
with freeze-out values $(T_f,\mu_B^f)$, and fireball volume $V_f$ depending on the collision energy  $\sqrt {s_{NN}}$.
Furthermore, for collision energies  $\sqrt {s_{NN}}>10$ GeV, these freeze-out parameters agree with the results from lattice QCD calculations for the location of the pseudo-critical line of the chiral transition \cite{DElia:2018fjp,HotQCD:2018pds,Borsanyi:2020fev} introduced in Eq. \ref{TpcmuB}.  

\begin{marginnote}[]
\entry{chemical freeze-out}{The stage in a high- energy HIC when the abundances of different particle types become fixed. }
\end{marginnote}

In \textbf{Figure~\ref{fig:HICEoS}} ({\it left}) we show chemical freeze-out parameters ($T_f, \mu_B^f)$, determined from fits to experimental data in central heavy-ion collisions at different $\sqrt {s_{NN}}$, together with the chiral crossover phase boundary obtained from lattice QCD calculations.   
The observed coincidence of chemical freeze-out and chiral crossover, together with  
the remarkable description, within the HRG model,   of the absolute yields of all measured hadrons in central nuclear collisions at energies $ \sqrt {s _ {NN}}> 10$ GeV, provide  strong evidence that in HIC hadrons are produced, and their yields are established,  at the   QCD phase boundary from hadronizing QGP 
\cite{Braun-Munzinger:2003pwq,Andronic:2017pug,Andronic:2026cdu}.

The measured yields of the lightest mesons and baryons, such as pions, kaons, protons,  or lambdas, receive a leading contribution from resonance decays. 
Thus, knowledge of the complete hadronic mass spectrum in Eq. \ref{yieldR} beyond what is known and listed in the PDG is of importance. 
For example, accounting for the contribution of strange-baryon or charm-baryon resonances predicted within the quark model or the string mass 
spectrum in the HRG model improves quantitative agreement with lattice QCD results, for instance for the baryon-number flavor correlations,  $\chi^{BS}_{13}/\chi^{S}_{4}$ and  $\chi^{BC}_{13}/\chi^{C}_{4}$  shown in \textbf{Figure \ref{fig:fluctuations}}~(right), as well as the HRG model description of strange- and charm-baryon multiplicity data in HIC \cite{Cleymans:2020fsc,Braun-Munzinger:2024ybd,Andronic:2026cdu}. 

{This good agreement gives further support to the general observation that in the energy range covered by the AGS up to LHC, the number of charged particles and the volume of the system in central HIC are large enough to be described by 
equation of state and thermal hadron multiplicities in the HRG model using the GC ensembles  
\cite{Braun-Munzinger:2003pwq, Andronic:2026cdu}.}
At lower energies and even for mid-central and peripheral HIC at the LHC, the C and GC results for charged particle yields differ \cite{Braun-Munzinger:2003pwq}. Such differences are quantified, e.g., by the observed suppression of strange and multi-strange particle yields 
\cite{ALICE:2016fzo}
in peripheral relative to central HIC, which increases with the strangeness content of the particles and decreasing centrality \cite{Braun-Munzinger:2003pwq, Hamieh:2000tk, Cleymans:2020fsc}.  Furthermore, as noted already in the previous subsection, 
we stress that calculations implementing exact charge conservation also become important for the description of higher-order cumulants measured in HIC.

\subsection{Hadronization of heavy-flavor  hadrons at the QCD phase boundary} 

The  HRG with the QM or string-mass spectrum successfully describes the thermodynamics of the confined phase up to near $T_{pc}(\hmu_B)$  in the light- and charm-quark 
hadron sectors. However, unlike light-quark hadrons, charm-hadron yields measured in HIC differ substantially from HRG model predictions. At the LHC, the thermal multiplicity of open charm mesons at the phase boundary, calculated in the charm sector from Eq. \ref{yieldR},  is 30 times lower than the data,  and for  $J/\psi$ mesons this factor is as much as 900 \cite{Andronic:2017pug}. 
 In the Statistical Hadronization Model of charm (SHMc) \cite{Braun-Munzinger:2000csl}
such differences are
attributed to the off-chemical-equilibrium population of charm quark-antiquark pairs in a QGP \cite{Braun-Munzinger:2000csl,Andronic:2003zv}.  In HIC, heavy quark pairs are dominantly produced in the initial parton-parton scatterings; they enter the QGP and thermalize but preserve the off-chemical-equilibrium population up to hadronization at the phase boundary. 

The off-chemical equilibrium of charm quarks is accounted for by introducing the fugacity  $g_c$, which modifies the thermal density of hadrons composed of $N_{c+\bar c}$ quarks and antiquarks by a multiplicative factor $g_c^{N_{c+\bar c}}$.  The value of $g_c$  is obtained by solving the charm balance equation 
\cite{Braun-Munzinger:2000csl,Andronic:2003zv}. 
In central Pb-Pb collisions at $\sqrt{s_{NN}}=2.76$ TeV, the value $g_c\simeq 30$ quantifies a large increase in open charm and $J/\psi$ yields relative to HRG model predictions, which is needed to explain the data \cite{Andronic:2017pug}. 

Early on, the SHMc, with additional input for the initial number of charm-anticharm quark pairs, consistently described $J/\psi$ yields in HIC at SPS and RHIC using the same freeze-out parameters as for light-quark hadrons \cite{Andronic:2003zv,Andronic:2006ky,Andronic:2017pug,Andronic:2011yq}. 
The novel prediction of the SHMc was enhanced $J/\psi$ meson production in HIC, relative to the scaled pp value, at the LHC compared with what was previously observed at SPS and RHIC.  
Because of the higher initial energy density reached at the LHC than at SPS and RHIC, the opposite, namely a reduction of $J/\psi$ meson yields through dissociation, was expected \cite{Satz:2006kba,Andronic:2015wma}. 
It took nearly two decades to confirm and observe the above SHMc-predicted enhancement of $J/\psi$ yields  \cite{Andronic:2015wma,Andronic:2011yq,Andronic:2017pug,Andronic:2026cdu},  and to verify a long-disputed model assumption of charm quark thermalization,  through the first measurement of the elliptic flow of open charm mesons in HIC at the LHC by the ALICE experiment.   
 
The SHMc successfully describes the observed production of open charm mesons,  baryons and $J/\psi$ in nucleus-nucleus collisions at LHC energies
\cite{Andronic:2017pug,Braun-Munzinger:2024ybd, Andronic:2026cdu}. 
However, to quantify  e.g. $\Lambda_c^+$ yields, one needs to account for the contribution from missing charmed baryon resonances in the PDG mass spectrum, 
as  seen when comparing HRG model and LQCD results 
in \textbf{Figure~\ref{fig:charm-cumulants}}~({\it right}).
In fact, the  $\Lambda_c^+$ yield calculated in the SHMc with the PDG mass spectrum is a factor of two lower than the data ~\cite{Braun-Munzinger:2024ybd, Andronic:2026cdu}. 
One also observes suppression of the $D_s^+/D^0$ yield ratio in p-p relative to Pb-Pb collisions, which may be linked to canonical strangeness suppression or dynamical effects \cite{Braun-Munzinger:2024ybd, Song:2026wrm}.

\section{Interplay between liquid-gas and chiral phase transitions}

\begin{figure}
    \centering
    \begin{minipage}{0.42\textwidth}\includegraphics[width=1.0\textwidth]{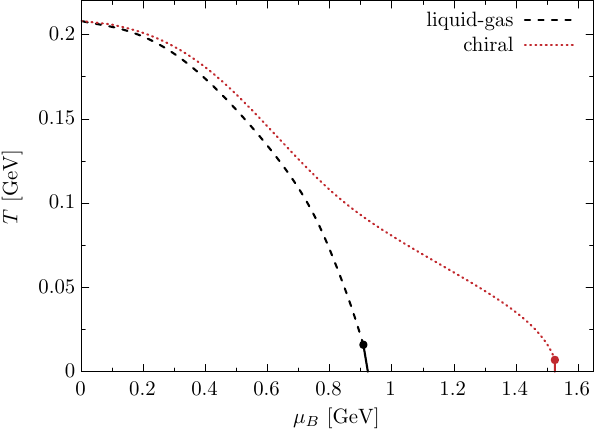}
     \end{minipage}
     \;\;\;\;
     \begin{minipage}{0.5\textwidth}\includegraphics[width=0.88\textwidth]{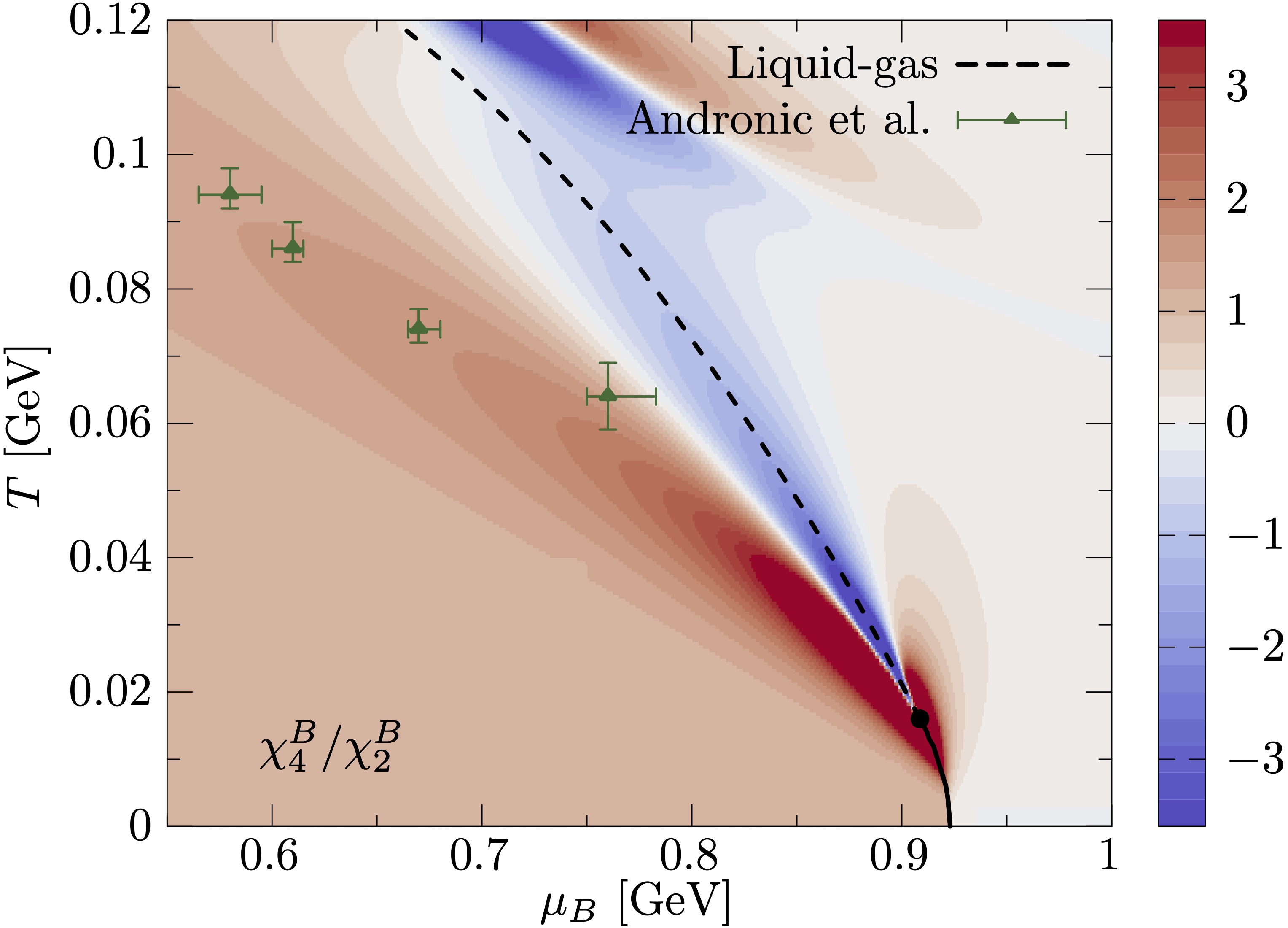}
     \end{minipage}
    \caption{
    {\it Left:} Phase diagram obtained in the parity doublet model. Shown are the liquid-gas (black dotted line) and chiral (red dash-dotted line) phase transition/crossover lines. Circles indicate the critical points, below which the transitions are first order. {\it Right:} Heat map of net-baryon number kurtosis, $\chi^B_4/\chi^B_2$, in the vicinity of the liquid-gas transition (black dashed line). 
    The green triangles mark the freeze-out points obtained from HIC data as in Ref.~\cite{Recchi:2026sgo}. 
    The figures are based on results presented in \cite{Koch:2023oez, Marczenko:2024nge}.
    In both figures, 
crossover transition lines are defined by the minima of the derivative of the chiral condensate with respect to auxiliary chemical potentials coupled to the nucleon and its parity partner (see Ref.~\cite{Koch:2023oez}).
    }
    \label{fig:PDM_phase_x2}
\end{figure}

The freeze-out temperatures and chemical potentials extracted from hadron yields in HIC are in good agreement with lattice QCD calculations up to $\mu_B\simeq 3T_{pc}^0\simeq450$~MeV. At larger values of $\mu_B$, this correspondence becomes less clear. Although the extrapolation of lattice QCD results for $T_{pc}(\hmu_B)$ to larger $\hmu_B$ is hampered by the sign problem, various calculations suggest that the freeze-out temperature, $T_f(\mu_B)$, lies below $T_{pc}(\mu_B)$ for $\mu_B>450$~MeV.

The existence of a critical point terminating the pseudo-critical line originating at $\mu_B=0$ remains to be established. In contrast, experimental studies provide evidence for a critical endpoint of the first-order nuclear liquid-gas transition at about $T_{LG}\simeq15$~MeV~\cite{Viola:2006fh,Elliott:2013pna}. The physical significance and theoretical understanding of the liquid-gas transition in nuclear matter have been reviewed extensively, e.g., in Refs.~\cite{Fukushima:2013rx,Kaiser:2026msy}. HIC experiments at RHIC currently probe freeze-out conditions down to temperatures of about $T_f\simeq60$~MeV, with the freeze-out line approaching the liquid-gas region as the collision energy is lowered.

Effective descriptions of baryonic matter are therefore particularly useful at large $\mu_B$. The parity doublet model (PDM)~\cite{Detar:1988kn,Jido:2001nt,Zschiesche:2006zj} provides a framework in which both nuclear interactions and the restoration of chiral symmetry can be described. In its two-flavor formulation, the positive-parity nucleon, $N_+(939)$, and its negative-parity partner, $N_-(1535)$, form a chiral doublet in the mirror assignment. The resulting phase diagram contains a nuclear liquid-gas transition at low density and a separate chiral transition at higher density, as shown in the left panel of \textbf{Figure~\ref{fig:PDM_phase_x2}}.

The liquid-gas transition also leaves a pronounced imprint on baryon-number fluctuations. \textbf{Figure~\ref{fig:PDM_phase_x2}}~(right) shows the net-baryon kurtosis, $\chi_4^B/\chi_2^B$, in the vicinity of the liquid-gas crossover. Strong variations occur around the crossover line, while the 
freeze-out points move toward this region at lower collision energies. Consequently, the nuclear liquid-gas transition has to be taken into account when interpreting higher-order baryon-number fluctuations in searches for critical behavior at large baryon density.

\section{Conclusions}

Studies of the thermodynamics of strong-interaction matter at high temperature and densities remain a very active
field of research in experimental and theoretical nuclear and high-energy physics.

In this overview article, we focused 
on the chiral phase transition and its interplay with the transition
from confined quarks at low temperature, well described by a hadron resonance gas, to a strongly interacting medium of thermal 
quasi-particles at high temperature and densities, which provides evidence for the coexistence of hadron-like as well as quark-like
degrees of freedom. Our discussion made use of recent developments in lattice QCD, FRG, and various phenomenological model calculations, as well as data 
from ultra-relativistic nucleus–nucleus collision experiments.

We presented results on the
influence of chiral symmetry breaking and confinement on the pseudo-critical (crossover) transition at 
vanishing and small net-baryon number densities and
 discussed chiral symmetry restoration in the vicinity of the liquid-gas phase transition 
at low temperature.  

The link between the systematics of particle-production yields in ultra-relativistic heavy-ion collisions and the thermodynamic properties of strongly interacting matter near the chiral crossover was also emphasized. 

The outstanding open question in studies of the QCD phase diagram is still whether or not a chiral critical endpoint exists that marks the starting point for
a high-density region where a line of first-order chiral phase transitions would exist.

%Disclosure
\section*{DISCLOSURE STATEMENT}
The authors are not aware of any affiliations, memberships, funding, or financial holdings that
might be perceived as affecting the objectivity of this review. 

% Acknowledgements
\section*{ACKNOWLEDGMENTS}
This work was supported by the Deutsche Forschungsgemeinschaft (DFG, German Research Foundation) - Project numbers 315477598-TRR 211 and 460248186 (PUNCH4NFDI).  K.~R.  is supported by the National Science Centre (NCN), Poland, under OPUS Grant No.~2022/45/B/ST2/01527, and the Polish Ministry of Science and Higher Education. M. M. is supported by the World Premier International Research Center Initiative (WPI) under MEXT, Japan. M.M. and K.R. acknowledge collaboration with  Lo PM, McLerran L, and  Sasaki C. K.R. also acknowledges discussion and collaboration with Andronic A, Braun-Munzinger P, and Stachel J.    

\bibliographystyle{ar-style5}
\bibliography{review}

\end{document}